\documentclass[aps,prl,reprint,superscriptaddress]{revtex4-2}

\usepackage{amsmath,amssymb}
\usepackage{bm}
\usepackage{graphicx}
\usepackage[hidelinks]{hyperref}

\usepackage{amsmath,amssymb,mathtools,bm}
\usepackage{booktabs}
\usepackage{placeins}

\begin{document}

\title{Inverse Scattering Method Solves the Problem of Full Statistics of Local Time in the Symmetric Simple Exclusion Process}

\author{Baruch Meerson}
\email{meerson@mail.huji.ac.il}
\author{Naftali R. Smith}
\email{naftalismith@gmail.com}
\affiliation{Racah Institute of Physics, Hebrew University of Jerusalem, Jerusalem 91904, Israel}

\begin{abstract}
Using the inverse scattering method, we derive the exact long-time large-deviation function of local time in the one-dimensional symmetric simple exclusion process, a paradigmatic interacting many-particle system initially in a uniform equilibrium state. This is possible because, despite the singular source introduced by the local-time constraint, the governing equations retain complete integrability. A remarkable scaling relation further shows that the full statistics requires only the density at the observation point at the final time, without reconstructing the entire optimal evolution.
\end{abstract}

\maketitle

Large deviations in macroscopic systems out of equilibrium remain a central topic of statistical mechanics \cite{Ellis1985,DemboZeitouni1998,Derrida2007,Touchette2009,Touchette2018,Jack2020,JonaLasinio2023}. They probe rare-event tails essential for characterizing the full statistics of nonequilibrium observables such as particle and energy currents, activity, occupation times, and tagged-particle displacements. Diffusive lattice gases \cite{Spohn1991}, whose large-scale dynamics is governed by diffusive transport of conserved densities, provide a natural setting for such studies. A particularly versatile framework is the macroscopic fluctuation theory (MFT) \cite{Bertini2015}. Starting from fluctuating hydrodynamics, MFT describes fluctuations of the coarse-grained density and current. In the long-time limit, diffusive rescaling renders the noise weak, and the probability of a large fluctuation is determined by a variational principle for the optimal history. Its Euler--Lagrange equations form a pair of coupled nonlinear Hamiltonian PDEs for the density and its conjugate field, with boundary conditions imposed at different times. This formulation is powerful and broadly applicable, but exact solutions of genuinely time-dependent MFT boundary-value problems remain exceptional.

A major recent development has been the use of complete integrability and the inverse scattering method (ISM) to solve several such problems exactly. Bettelheim, Smith, and Meerson \cite{BettelheimSmithMeerson2022,BettelheimSmithMeerson2022b}, and later Bettelheim and Meerson \cite{BettelheimMeerson2024}, determined the full statistics of nonstationary heat transfer in the Kipnis--Marchioro--Presutti model and mass transfer in the simple inclusion process, respectively, by reducing the corresponding MFT equations to integrable derivative nonlinear Schr\"odinger systems of Kaup--Newell type and solving the associated inverse-scattering problems. Mallick, Moriya, and Sasamoto (MMS) determined the full statistics of the integrated current in the symmetric simple exclusion process (SSEP) by mapping its MFT equations to the standard Ablowitz--Kaup--Newell--Segur (AKNS) system \cite{MMS2022}. Related ISM methods were also developed by Krajenbrink and Le Doussal for weak-noise large deviations of the Kardar--Parisi--Zhang equation \cite{KrajenbrinkLeDoussal2021,KrajenbrinkLeDoussal2022}. Nevertheless, the list of nonstationary large-deviation problems solvable in this way remains quite short.

In this Letter we add to this list the full statistics of the \emph{local time} in the SSEP -- an extensively studied lattice gas model with exclusion interactions, see e.g.  \cite{Spohn,KL99,L99,SZ95,D98,S00,BE07,KRB10}.
For a one-dimensional lattice gas, observed during a time $T$, 
the local time is defined as
\begin{equation}
R=\frac{1}{T}\int_0^T \rho(0,t)\,dt ,
\label{eq:Rphysical}
\end{equation}
where $\rho(x,t)$ is the stochastic coarse-grained particle density. 
Clearly, $R$ is the fraction of time for which the lattice site at the origin is occupied.
Local time is a classical observable of stochastic processes, dating back to L\'evy~\cite{Levy1940}; it is closely related to occupation or residence times and appears naturally in diffusion-controlled reactions, where it can control the reaction yield through the time reactants spend near a localized receptor~\cite{WilemskiFixman1973,BenichouEtAl2005}. Extensively studied for single-particle motion~\cite{MajumdarComtet2002,BrayMajumdarSchehr2013}, many-particle local-time statistics has only recently begun to be explored~\cite{BurenevMajumdarRosso2023,SmithMeerson2024}. Recently the complete MFT formulation of this problem -- the MFT equations, the conditions at spatial infinity, and the initial- and final-time conditions -- became available for an arbitrary diffusive lattice gas initially in a uniform state~\cite{SmithMeerson2024}. For noninteracting random walkers (RWs) 
the complete large-deviation function, closely related to the microscopic result of Burenev, Majumdar, and Rosso for noninteracting Brownian particles~\cite{BurenevMajumdarRosso2023} was obtained; for general interacting diffusive lattice gases  the variance of $R$ was calculated~\cite{SmithMeerson2024}.

Until now, no full distribution $\mathcal P(R)$ was known for interacting particle systems.  To our knowledge,  the SSEP we consider here provides the first fully solvable interacting case. At long times one expects a large-deviation behavior
\begin{equation}
\mathcal P(R)\asymp \exp\!\left[-\sqrt{T}\,s(R)\right],
\label{eq:LDP}
\end{equation}
and our goal here is to determine the rate function $s(R)$ exactly for an 
equilibrium initial state with uniform mean density $\rho_0$. Within MFT formalism, $s(R)$ is the minimum, over all histories realizing the prescribed $R$, of the total cost: the dynamical MFT action plus 
the equilibrium cost of the initial density profile \cite{SmithMeerson2024}.

As we show here, the solution rests on two unexpected 
simplifications. First, we uncover a virial-type identity, apparently new in the MFT context. Remarkably, although the conditioned observable (\ref{eq:Rphysical}) is an integral over the entire history rather than a terminal-time quantity, this identity reduces its full large-deviation statistics to a single endpoint density,
\begin{equation}
r(\Lambda)=\rho(0,T;\Lambda).
\label{eq:rIntro}
\end{equation}
Here $\rho(x,t;\Lambda)$ denotes the deterministic optimal MFT density history, while $\Lambda$ is the Lagrange multiplier enforcing the prescribed $R$, or equivalently the bias conjugate to $R$. Second, although the local-time constraint produces a singular $\delta$-function source in the MFT equations below, this singularity turns out not to destroy the integrability of the SSEP MFT equations uncovered by MMS. Under their transformation \cite{MMS2022} it becomes an integrable point defect joining two AKNS scattering problems on the two half-lines. The initial- and final-time conditions then reduce the matrix scattering problem to a scalar Wiener--Hopf factorization. This yields $r(\Lambda)$ in closed integral form, after which the scaled cumulant generating function (SCGF), $R(\Lambda)$, and the large-deviation function follow by quadrature. We verify the resulting exact expressions against known limiting results and by a direct numerical solution of the original MFT boundary-value problem.

\paragraph{MFT formulation.---}
The complete MFT equations and boundary conditions for local time in an
arbitrary diffusive lattice gas were derived by Smith and
Meerson~\cite{SmithMeerson2024}. Here we specialize this general formulation
to the SSEP, for which $0\leq R\leq1$. After the diffusive rescaling $t/T\to t$ and
$x/\sqrt{T}\to x$ the observation time is unity and the local-time constraint becomes
\begin{equation}
R=\int_0^1\rho(0,t)\,dt.
\label{eq:Rscaled}
\end{equation}
The coarse-grained description of the SSEP is obtained through the fluctuating hydrodynamics framework \cite{Spohn} and is given by the Langevin equation
\begin{equation}
\rho_{t}=\partial_{x}\left(\rho_{x}-\sqrt{2\rho\left(1-\rho\right)}\,\eta\right) \, ,
\label{eq:Langevin}
\end{equation}
where $\eta\left(x,t\right)$ is a delta-correlated Gaussian noise:
$\left\langle \eta\left(x,t\right)\right\rangle =0$ and
$\left\langle \eta\left(x,t\right)\eta\left(x',t'\right)\right\rangle =\delta\left(x-x'\right)\delta\left(t-t'\right)$.
The MFT equations for the SSEP are
\begin{align}
\rho_t&=\partial_x\!\left[\rho_x-2\rho(1-\rho)p_x\right],
\label{eq:SSEPrho}\\
p_t&=-p_{xx}-(1-2\rho)p_x^2-\Lambda\delta(x),
\label{eq:SSEPp}
\end{align}
where $p(x,t)$ is the conjugate MFT field. These equations have the Hamiltonian form
$\rho_t=\delta\mathcal H_\Lambda/\delta p$ and
$p_t=-\delta\mathcal H_\Lambda/\delta\rho$, with
\begin{equation}
\mathcal H_\Lambda=
\int_{-\infty}^{\infty}dx\,
\left[-\rho_xp_x+\rho(1-\rho)p_x^2\right]
+\Lambda\rho(0,t).
\label{eq:Hamiltonian}
\end{equation}
The last term is the contribution of the local-time bias and generates
the singular $-\Lambda\delta(x)$ term in Eq.~\eqref{eq:SSEPp}.  Since
$\mathcal H_\Lambda$ has no explicit time dependence, it is conserved
along the optimal history.

What are the boundary conditions? The $\rho$ and $p$ fields approach $\rho_0$ and $0$, respectively, as $|x|\to\infty$.  For an  equilibrium initial state the initial density profile is itself optimized, with its equilibrium free-energy cost; this gives
\begin{equation}
p(x,0)=\ln\frac{\rho(x,0)}{1-\rho(x,0)}
-\ln\frac{\rho_0}{1-\rho_0},
\qquad p(x,1)=0.
\label{eq:temporalBC}
\end{equation}
These equations follow from minimizing the standard MFT action \cite{Bertini2015} corresponding to Eq.~\eqref{eq:Langevin}, with the additional term $\Lambda R$; for completeness, the derivation is reproduced in the Supplemental Material (SM)~\cite{SM}.  We define the SCGF $\mu(\Lambda)$ by 
\begin{equation}
\left\langle e^{\Lambda\sqrt{T}R}\right\rangle
\asymp e^{\sqrt{T}\mu(\Lambda)},
\qquad T\to\infty.
\label{eq:SCGFdef}
\end{equation}
It follows that
\begin{equation}
\mu(\Lambda)=\sup_R[\Lambda R-s(R)],
\label{eq:Legendre}
\end{equation}
so that, wherever $\mu(\Lambda)$ is differentiable,
$R(\Lambda)=\mu'(\Lambda)$ and $s=\Lambda R-\mu$ \cite{TouchetteNutshell}.

\paragraph{Virial identity.---}
A remarkable reduction, which does not appear to have been used previously in MFT, follows from a scaling argument in the spirit of the variational virial theorem of Fock \cite{Fock1930} and the related dilation identities \cite{Derrick1964,Pohozaev1965}. Indeed, a spatial dilation of the optimal history, $x\to\gamma x$, leaves $R$ invariant and preserves the boundary conditions in space and time. The SCGF $\mu(\Lambda)$ is the optimal value of the biased MFT functional, namely the bias term $\Lambda R$ minus the total cost. Since the original history is optimal, this functional is stationary with respect to the admissible dilation at $\gamma=1$. Combining this stationarity with conservation of the Hamiltonian~\eqref{eq:Hamiltonian} gives the virial relation
\begin{equation}
\mu(\Lambda)+\Lambda R(\Lambda)=2\Lambda r(\Lambda),
\qquad r(\Lambda)\equiv\rho(0,1;\Lambda),
\label{eq:virialtheorem}
\end{equation}
a compact derivation of which is given
in \hyperref[app:virial]{End Matter, Appendix~A}. 
Using the relation $R(\Lambda)=\mu'(\Lambda)$,
Eq.~\eqref{eq:virialtheorem} becomes the first-order ODE
\begin{equation}
\Lambda\mu'(\Lambda)+\mu(\Lambda)=2\Lambda r(\Lambda).
\label{eq:muODE}
\end{equation}
With $\mu(0)=0$, its solution is
\begin{equation}
\mu(\Lambda)=\frac{2}{\Lambda}\int_0^\Lambda \lambda r(\lambda)\,d\lambda.
\label{eq:mufromr}
\end{equation}
The remaining large-deviation quantities then follow from
\begin{equation}
R=2r-\frac{\mu}{\Lambda},
\qquad
s=\Lambda R-\mu=2\Lambda r-2\mu.
\label{eq:Rsfromr}
\end{equation}
Thus the full optimal space-time history is unnecessary: it suffices to determine the single endpoint density $r(\Lambda)$.

\paragraph{Integrable point defect.---}
Away from $x=0$, Eqs.~\eqref{eq:SSEPrho} and \eqref{eq:SSEPp} coincide with the integrable SSEP MFT equations of MMS~\cite{MMS2022}.  Their transformation is
\begin{align}
\phi(x,t)&=\int_{-\infty}^{x}dy\,[1-2\rho(y,t)]p_y(y,t),
\label{eq:phidef}\\
U&=e^{-\phi}\!\left[\rho_x-\rho(1-\rho)p_x\right],
\qquad
V=-e^\phi p_x,
\label{eq:UVdef}
\end{align}
which maps the dynamics on each half-line to the AKNS system
\begin{equation}
U_t=U_{xx}-2U^2V,
\qquad
V_t=-V_{xx}+2UV^2.
\label{eq:AKNS}
\end{equation}
The AKNS equations are completely integrable via the Zakharov-Shabat ISM. 
They coincide with the compatibility condition of the auxiliary linear system $\Psi_x=L\Psi$, $\Psi_t=M\Psi$, whose coefficient matrices $L$ and
$M$ form a Lax pair~\cite{AblowitzSegur1981}.  The explicit matrices $L$ and
$M$ are given in \hyperref[app:scalarfactor]{End Matter, Appendix~B}.  Here $\Psi$ is a
two-component auxiliary vector, $L$ and $M$ depend on the spectral
parameter $k$, and the fields $U,V$ appear in the off-diagonal entries of
$L$.  The compatibility condition $\Psi_{xt}=\Psi_{tx}$, equivalently
\begin{equation}
L_t-M_x+[L,M]=0,
\label{eq:zerocurvature}
\end{equation}
reproduces Eq.~\eqref{eq:AKNS}; the advantage is that the nonlinear
dynamics becomes a simple evolution of the associated scattering data.

The mirror symmetry used below is not an additional assumption: symmetrization of the convex density--current variational problem shows that the global optimal history is mirror-symmetric; see the SM~\cite{SM}.

Integrating Eqs.~\eqref{eq:SSEPrho} and~\eqref{eq:SSEPp} across $x=0$, and using reflection symmetry, gives
\begin{equation}
\rho_x(0^\pm,t)\!=\!\mp\Lambda\rho(0,t)[1-\rho(0,t)],
\;\;\;
p_x(0^\pm,t)\!=\!\mp\frac{\Lambda}{2},
\label{eq:origintraces}
\end{equation}
Equation~\eqref{eq:UVdef} then gives the matching conditions
\begin{align}
U(0^\pm,t)&=\mp\frac{\Lambda}{2}\rho(0,t)[1-\rho(0,t)]e^{-\phi(0,t)},\nonumber\\
V(0^\pm,t)&=\pm\frac{\Lambda}{2}e^{\phi(0,t)}.
\label{eq:UVtraces}
\end{align}
In the inverse-scattering description of an integrable defect, one seeks a
matrix $\mathcal D(t;k)$ relating the auxiliary vectors on the two sides,
$\Psi(0^+,t;k)=\mathcal D(t;k)\Psi(0^-,t;k)$~\cite{Caudrelier2008}.
For this relation to be preserved by the time evolution, differentiation
with respect to $t$, together with $\Psi_t=M\Psi$, requires
\begin{equation}
\mathcal D_t=M_+\mathcal D-\mathcal D M_-,
\qquad M_\pm\equiv M(0^\pm,t;k).
\label{eq:defectcompat}
\end{equation}
The calculation in the SM~\cite{SM} shows that, within the simplest rational
form tending to the $2\times2$ identity matrix $I$ as $|k|\to\infty$, the
matching conditions~\eqref{eq:UVtraces} and
Eq.~\eqref{eq:defectcompat} give
\begin{equation}
\mathcal D=I+\frac{\Lambda}{4ik}
{\setlength{\arraycolsep}{2pt}\begin{pmatrix}
1-2\rho(0,t)&2e^{\phi(0,t)}\\
2\rho(0,t)[1-\rho(0,t)]e^{-\phi(0,t)}&-1+2\rho(0,t)
\end{pmatrix}} .
\label{eq:defectmatrix}
\end{equation}
Therefore the matching relation is preserved by the AKNS evolution, and the
local-time source becomes an integrable point defect joining two half-line
AKNS problems.

The equilibrium initial condition provides a further simplification.
Detailed balance, together with the time-reversal invariance of
Eq.~(\ref{eq:Rscaled}), makes the optimal history time symmetric:
$\rho(x,t)=\rho(x,1-t)$. (This remarkable symmetry does not imply
equilibrium dynamics: for $\Lambda \neq 0$ the conditioned optimal path is
a \emph{nonequilibrium} excursion away from the uniform state.)  Using
this time-reflection symmetry, Eqs.~\eqref{eq:temporalBC} and
\eqref{eq:UVdef} yield~\cite{SM}
\begin{equation}
\!\!\!U(x,0)=0,\;\; V(x,1)=0,\;\;
V(x,0)=-\frac{U(x,1)}{\rho_0(1-\rho_0)}.
\label{eq:triangularBC}
\end{equation}
Because $U(x,0)=0$ and $V(x,1)=0$, the matrices that propagate $\Psi$ in
$x$ are triangular at $t=0$ and $t=1$.  This reduces the remaining matrix
problem to a scalar factorization.

\paragraph{Solution.---}
Define the half-line transforms of the terminal field,
\begin{align}
B_+(k)&=\int_0^\infty U(x,1)e^{-2ikx}\,dx,\nonumber\\
B_-(k)&=\int_{-\infty}^0 U(x,1)e^{-2ikx}\,dx,
\label{eq:Bpm}
\end{align}
Because the integrations are over opposite half-lines, $B_+$ and $B_-$ are analytic for $\operatorname{Im}k<0$ and $\operatorname{Im}k>0$, respectively; reflection symmetry gives $B_-(k)=-B_+(-k)$.  The resulting triangular half-line transfer matrices (which propagate $\Psi$ in $x$) are explicit in terms of $B_\pm$.  Composing them with the defect matrix and using the simple AKNS time evolution of the scattering data yields (see \hyperref[app:scalarfactor]{End Matter, Appendix~B})
\begin{align}
&\!\left[2ik\!-\!\frac{\Lambda}{2}(1-2r)\!+\!\Lambda B_+(k)\right]\!\times \! \left[2ik\!+\!\frac{\Lambda}{2}(1-2r)\!+\!\Lambda B_-(k)\right]\nonumber\\
& =- 4k^2-\!\frac{\Lambda^2}{4}
\!+\!\rho_0(1-\rho_0)\Lambda^2e^{-4k^2}.
\label{eq:scalarfactor}
\end{align}
where $r=r(\Lambda)$.  Remarkably, $r(\Lambda)$ has disappeared from the right-hand side.  Equation~\eqref{eq:scalarfactor} is therefore a scalar Wiener--Hopf problem: a known function on the real $k$ axis must be split into factors analytic in the lower and upper half-planes.

For the solution continuously connected to $\Lambda=0$, one must factor out
the pair of zeros $2ik=\pm\alpha(\Lambda)$ that remains finite as
$\Lambda\to0$; all other zeros recede to infinity in this limit~\cite{SM}.
Here
\begin{equation}
\alpha^2(\Lambda)=\frac{\Lambda^2}{4}
-W_0\!\left[\rho_0(1-\rho_0)\Lambda^2e^{\Lambda^2/4}\right].
\label{eq:alpha}
\end{equation}
Here $W_0$ is the principal branch of the Lambert $W$ function,
$W_0(x)e^{W_0(x)}=x$, and the sign of $\alpha$ is fixed by
$\alpha(\Lambda)/\Lambda \rightarrow (1-2\rho_0)/2$ at $\Lambda \to 0$. 
Factoring out $4k^2+\alpha^2(\Lambda)$, which contains this zero pair, leaves the known real-axis function
\begin{equation}
\mathcal G(k)=
\frac{4k^2+\frac{\Lambda^2}{4}
[1-4\rho_0(1-\rho_0)e^{-4k^2}]}
{4k^2+\alpha^2(\Lambda)}
\label{eq:Gdef}
\end{equation}
which is positive and tends to unity as $|k|\to\infty$.  It therefore has a
unique normalized zero-index factorization into zero-free functions analytic
in the lower and upper half-planes~\cite{Noble1958}.  Equation~\eqref{eq:scalarfactor}
and the analyticity of $B_\pm$ identify these functions with the two
normalized brackets on its left-hand side.  Taking the logarithm of this
product and applying the lower-half-plane Cauchy projection gives
\begin{align}
&\frac{2ik-\frac{\Lambda}{2}(1-2r)+\Lambda B_+(k)}
{2ik-\alpha}
\nonumber\\[-1mm]
&\quad=\exp\!\left[-\frac{1}{2\pi i}
\int_{-\infty}^{\infty}\frac{\ln \mathcal G(q)}{q-k}\,dq\right],
\qquad \operatorname{Im}k<0 .
\label{eq:WHexplicit}
\end{align}
The corresponding upper-half-plane factorization gives the same
$r(\Lambda)$, by $B_-(k)=-B_+(-k)$.  Finally,
$B_+(k)=O(k^{-1})$ for large $|k|$; matching the first subleading ($1/k$) term in Eq.~\eqref{eq:WHexplicit} determines $r(\Lambda)$ and gives
\begin{align}
r(\Lambda)={}&\frac12-\frac{\alpha(\Lambda)}{\Lambda}
+\frac{1}{\pi\Lambda}\int_{-\infty}^{\infty}dk\,
\nonumber\\[-1mm]
&\times\ln\!\left[
\frac{4k^2+\dfrac{\Lambda^2}{4}
\left[1-4\rho_0(1-\rho_0)e^{-4k^2}\right]}
{4k^2+\alpha^2(\Lambda)}\right].
\label{eq:rfinal}
\end{align}
See Ref.~\cite{SM} for further factorization details.  Equation~\eqref{eq:rfinal} satisfies $r(0)=\rho_0$.  At half filling the zero pair collapses at $k=0$ ($\alpha=0$), making the factorization degenerate; the corresponding limiting form is derived in Ref.~\cite{SM}.  Substitution of Eq.~\eqref{eq:rfinal} into Eqs.~\eqref{eq:mufromr} and \eqref{eq:Rsfromr} yields $\mu(\Lambda)$, $R(\Lambda)$, and $s(\Lambda)$, and hence the complete local-time statistics.

As a natural check, expansion at small bias gives~\cite{SM}
\begin{equation}
\mu(\Lambda)=\rho_0\Lambda+\frac{2\rho_0(1-\rho_0)}{3\sqrt{\pi}}\Lambda^2+O(\Lambda^3),
\label{eq:smallbias}
\end{equation}
which reproduces the variance obtained in Ref.~\cite{SmithMeerson2024}.  The strong-bias limits also give the exact costs at the edges of the SSEP support~\cite{SM}.  For $0<\rho_0<1/2$,
\begin{align}
s(0)&=\frac{\operatorname{Li}_{3/2}[4\rho_0(1-\rho_0)]}{\sqrt{\pi}},\nonumber\\
s(1)&=s(0)+4\sqrt{-\ln[4\rho_0(1-\rho_0)]},
\label{eq:endpointcosts}
\end{align}
where $\operatorname{Li}_\nu$ is the polylogarithm; for $\rho_0>1/2$ the two values are interchanged by particle--hole symmetry ($\rho\to1-\rho$, $R\to1-R$), while at $\rho_0=1/2$ both equal $\zeta(3/2)/\sqrt{\pi}$, where $\zeta(...)$ is the zeta function.
For $0<\rho_0<1/2$, our value of $s(0)$ agrees with the exact target-survival result of Grabsch \emph{et al.}~\cite{GrabschEtAl2024,SM}: the full-line event $R=0$ comprises two independent half-line survival events and therefore has twice the half-line action.

\begin{figure}[t]
\includegraphics[width=0.7\columnwidth]{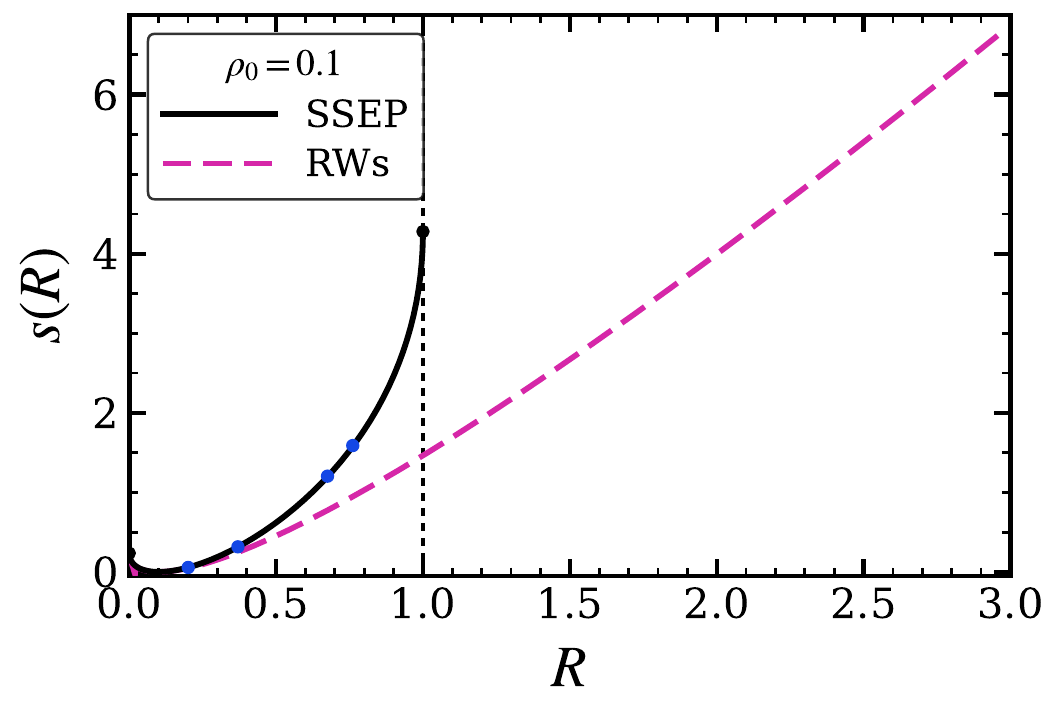}
\caption{Large-deviation function $s(R)$ for the SSEP at $\rho_0=0.1$ (solid line).  The dashed line is the exact result for noninteracting RWs.  Blue circles are obtained by direct numerical solution of the MFT boundary-value problem; the black point at $R=1$ is the exact endpoint value from Eq.~\eqref{eq:endpointcosts}.  The dotted vertical line marks the exclusion bound $R=1$.}
\label{fig:sR}
\end{figure}

Figure~\ref{fig:sR} shows the resulting rate function for $\rho_0=0.1$.  The exact SSEP curve agrees with a direct numerical solution of the original two-time MFT boundary-value problem by the Chernykh--Stepanov back-and-forth iteration algorithm~\cite{CS,SM}.  For comparison we also show the exact result for noninteracting RWs~\cite{SmithMeerson2024}.

As to be expected, at low density the exclusion interaction has only a minor effect on  \emph{typical} fluctuations, as illustrated in Fig.~\ref{fig:sR} for $\rho_0=0.1$. However, it becomes decisive in the large-$R$  tail, where it imposes the bound $R\le 1$.

In summary, we have determined the complete long-time statistics of the local time of the one-dimensional SSEP. Our exact solution of this 
large-deviation problem shows that conditioning on a local observable does not need to destroy the ISM integrability of an MFT formulation: here the singular source is absorbed into an integrable AKNS defect, while the virial identity reduces the large-deviation statistics to a single endpoint density.  These two features can provide a useful route toward exact solutions for a broader class of large-deviation problems in macroscopic systems out of equilibrium, including problems with singular local sources, which have remained inaccessible to exact ISM analysis until now.

Our research is supported by the Israel Science Foundation (Grants
Nos.~1579/25 and 2651/23) and by the Binational Science Foundation through
Grant No.~2024162. NRS acknowledges support from the Golda Meir Fellowship.
This research was also supported in part by NSF Grant No.~PHY-2309135 to the
Kavli Institute for Theoretical Physics (KITP).

\addtocontents{toc}{\protect\setcounter{tocdepth}{-1}}

\let\oldaddcontentsline\addcontentsline
\renewcommand{\addcontentsline}[3]{}

\section*{End Matter}

\subsection*{Appendix A: Derivation of the virial identity}
\label{app:virial}

Here we derive Eq.~\eqref{eq:virialtheorem}.  Denote by $h_0$ the
Hamiltonian density without the local-time-bias term,
\begin{equation}
h_0=-\rho_xp_x+\rho(1-\rho)p_x^2
\end{equation}
and, for the optimal history, define
\begin{align}
\mathcal K&=\int_0^1dt\int_{-\infty}^{\infty}dx\,h_0,
\nonumber\\
C&=-\mathcal I_{\rm in}
-\int_0^1dt\int_{-\infty}^{\infty}dx\,p\rho_t,
\label{app:KC}
\end{align}
where $\mathcal I_{\rm in}$, defined in Eq.~(S4) of the SM~\cite{SM}, is the
equilibrium cost of the equilibrium initial profile.  Evaluated along the
optimal history, the biased functional has the value
$\mu=\mathcal K+C+\Lambda R$.

For the dilation
$\rho_\gamma(x,t)=\rho(\gamma x,t)$ and
$p_\gamma(x,t)=p(\gamma x,t)$, all boundary conditions in space and time
are preserved and $R[\rho_\gamma]=R[\rho]$.  Furthermore,
$\mathcal K_\gamma=\gamma\mathcal K$ and
$C_\gamma=\gamma^{-1}C$.  Stationarity of the optimal history at
$\gamma=1$ therefore gives
\begin{equation}
\mathcal K=C,
\qquad
\mu=2\mathcal K+\Lambda R.
\label{app:stationarity}
\end{equation}
Since the Hamiltonian $\mathcal H_\Lambda$ defined in
Eq.~\eqref{eq:Hamiltonian} is conserved and the rescaled time interval is
unity,
\begin{equation}
\mathcal H_\Lambda
=\int_0^1\mathcal H_\Lambda(t)\,dt
=\mathcal K+\Lambda R
=\frac{\mu+\Lambda R}{2}.
\label{app:Haverage}
\end{equation}

It remains to evaluate the conserved Hamiltonian at $t=1^-$.  Although
$p(x,1)=0$, the source produces a corner layer.  The terminal-layer
analysis given in the SM~\cite{SM} shows that
$\int_{-\infty}^{\infty}h_0(x,t)\,dx\to0$ as $t\to1^-$.  The localized
term $\Lambda\rho(0,t)$ then tends to $\Lambda r$, where
$r=\rho(0,1;\Lambda)$.
Thus $\mathcal H_\Lambda=\Lambda r$, and Eq.~\eqref{app:Haverage}
immediately yields
\begin{equation}
\mu+\Lambda R=2\Lambda r.
\end{equation}

\subsection*{Appendix B: Lax matrices and derivation of the scalar factorization}
\label{app:scalarfactor}

We give the transfer-matrix step leading to Eq.~\eqref{eq:scalarfactor}.
The two coefficient matrices introduced in the main text are
\begin{equation}
L=\begin{pmatrix}-ik&V\\U&ik\end{pmatrix},\qquad
M=\begin{pmatrix}
2k^2+UV&2ikV-V_x\\
2ikU+U_x&-2k^2-UV
\end{pmatrix}.
\label{app:Laxmatrices}
\end{equation}
Let $\sigma_3=\operatorname{diag}(1,-1)$.  Since
$L\to-ik\sigma_3$ as $|x|\to\infty$, we remove the free propagation by
introducing $\widehat\Psi=e^{ikx\sigma_3}\Psi$.  We define the left and
right half-line transfer matrices by
\begin{equation}
\widehat\Psi(0^-)=T_L^{(t)}\widehat\Psi(-\infty),\qquad
\widehat\Psi(+\infty)=T_R^{(t)}\widehat\Psi(0^+).
\label{app:transferdefinition}
\end{equation}
At $x=0$, $\widehat\Psi=\Psi$. 
The endpoint data \eqref{eq:triangularBC} then yield the triangular matrices
\begin{align}
T_R^{(1)}&=\begin{pmatrix}1&0\\B_+&1\end{pmatrix},&
T_L^{(1)}&=\begin{pmatrix}1&0\\B_-&1\end{pmatrix},
\nonumber\\
T_R^{(0)}&=\begin{pmatrix}1&B_-/g_0\\0&1\end{pmatrix},&
T_L^{(0)}&=\begin{pmatrix}1&B_+/g_0\\0&1\end{pmatrix}.
\label{app:Tendpoints}
\end{align}
Here $g_0=\rho_0(1-\rho_0)$.  Let $m=1-2r$ and $g=r(1-r)$.
Time reflection gives the same $r$ at $t=0$ and $t=1$. Writing the defect
matrix \eqref{eq:defectmatrix} in the form
$\mathcal D(t;k)=I+\mathcal C(t)/(2ik)$, we obtain at the two endpoints
\begin{equation}
\mathcal C(1)=\frac{\Lambda}{2}\begin{pmatrix}m&2\\2g&-m\end{pmatrix},
\qquad
\mathcal C(0)=\frac{\Lambda}{2}\begin{pmatrix}m&2g/g_0\\2g_0&-m\end{pmatrix}.
\label{app:Cendpoints}
\end{equation}
The whole-line transfer matrix is
$\mathcal T(t;k)=T_R^{(t)}\mathcal D(t;k)T_L^{(t)}$. We denote its
upper-right element by $\mathcal T_{12}$. Direct multiplication, using
Eqs.~\eqref{app:Tendpoints} and \eqref{app:Cendpoints}, gives
\begin{align}
\mathcal T_{12}(1;k)&=\frac{\Lambda}{2ik},
\nonumber\\
g_0\mathcal T_{12}(0;k)
&=B_++B_-+\frac{\Lambda}{4ik}
\bigl[m(B_+-B_-)+2g
\nonumber\\[-1mm]
&\hspace{31mm}+2B_+B_-\bigr].
\label{app:T12values}
\end{align}
As $|x|\to\infty$, Eq.~\eqref{app:Laxmatrices} gives
$M\to2k^2\sigma_3$. Hence
\begin{equation}
\partial_t\mathcal T=[2k^2\sigma_3,\mathcal T],\qquad
\mathcal T_{12}(1;k)=e^{4k^2}\mathcal T_{12}(0;k).
\label{app:T12evolution}
\end{equation}
Combining Eqs.~\eqref{app:T12values} and \eqref{app:T12evolution}, and
using $m^2+4g=1$, yields
\begin{equation}
\begin{split}
&\left[2ik-\frac{\Lambda m}{2}+\Lambda B_+\right]\!\times \!\left[2ik+\frac{\Lambda m}{2}+\Lambda B_-\right]
\\
&\hspace{12mm}=-4k^2-\frac{\Lambda^2}{4}
+g_0\Lambda^2e^{-4k^2},
\end{split}
\label{app:masterfactor}
\end{equation}
which is Eq.~\eqref{eq:scalarfactor}.  Its Wiener--Hopf solution,
including the treatment of all zeros of the factorization function and
the half-filling limit, is given in the SM~\cite{SM}.


\newcommand{\dd}{\mathrm{d}}
\newcommand{\ii}{\mathrm{i}}
\newcommand{\RR}{\mathbb{R}}
\newcommand{\erfc}{\operatorname{erfc}}
\newcommand{\Li}{\operatorname{Li}}
\newcommand{\sgn}{\operatorname{sgn}}
\renewcommand{\theequation}{S\arabic{equation}}

\begin{widetext}

\newpage

\setcounter{secnumdepth}{2}

%
%

\begin{large}
\begin{center}
Supplementary Material for\\  ``Inverse Scattering Method Solves the Problem of Full Statistics of Local Time in the Symmetric Simple Exclusion Process" by Baruch Meerson and Naftali R. Smith.
\end{center}
\end{large}


\renewcommand{\theequation}{S\arabic{equation}}
\setcounter{equation}{0}

\addtocontents{toc}{\protect\setcounter{tocdepth}{2}}
\let\addcontentsline\oldaddcontentsline

\tableofcontents

 \bigskip\bigskip

The End Matter section of the Letter gives the spatial-dilation derivation
of the virial identity and derives the scalar Wiener--Hopf equation.  Here
we supply the terminal corner-layer analysis used in the virial argument
and solve the factorization.  We also provide the full variational and
inverse-scattering calculations, limiting cases and symmetry checks,
the comparison with target survival on a half-line, the convexity analysis,
numerical verification and optimal profiles, and the derivation of the defect
matrix.

\section{MFT variational formulation}
\label{sm:sec-mft}

The complete MFT formulation of the local-time problem for an arbitrary
diffusive lattice gas, including the MFT equations, the conditions at spatial
infinity, and the initial- and final-time conditions, was derived by Smith and
Meerson~\cite{SmithMeerson2024s}. For completeness and convenience of the
reader, we reproduce the derivation here, specialized to the SSEP. After
diffusive rescaling, the observation interval is $0\leq t\leq1$, and the local
time is
\begin{equation}
 R[\rho]=\int_0^1\rho(0,t)\,\dd t.
\label{sm:R}
\end{equation}
For the SSEP, the density and current obey the standard MFT variational
principle~\cite{Bertini2015s},
\begin{equation}
 \rho_t+j_x=0,
\label{sm:continuity}
\end{equation}
and the dynamical cost of a history is
\begin{equation}
 \mathcal I_{\rm dyn}[\rho,j]
 =
 \int_0^1\dd t\int_{\RR}\dd x\,
 \frac{(j+\rho_x)^2}{4\rho(1-\rho)}.
\label{sm:Idyn}
\end{equation}
The annealed equilibrium initial profile is also optimized.  Its equilibrium cost
relative to a uniform state of density $\rho_0$ is
\begin{align}
 \mathcal I_{\rm in}[\rho(\cdot,0)]
 =\int_{\RR}\dd x\,\bigg[\rho(x,0)\ln\frac{\rho(x,0)}{\rho_0} +[1-\rho(x,0)]
 \ln\frac{1-\rho(x,0)}{1-\rho_0}
 \bigg].
\label{sm:Iin}
\end{align}

At fixed bias $\Lambda$, the scaled cumulant generating function (SCGF) is
the value of
\begin{equation}
 \Phi_\Lambda
 =
 \Lambda R-\mathcal I_{\rm in}-\mathcal I_{\rm dyn},
\label{sm:Phi}
\end{equation}
maximized over the density and current histories subject to
Eq.~\eqref{sm:continuity}.  Introduce a Lagrange multiplier
$p(x,t)$ for the continuity equation and vary
\begin{equation}
 \Phi_\Lambda
 -\int_0^1\dd t\int_{\RR}\dd x\,
 p(\rho_t+j_x).
\label{sm:constrainedPhi}
\end{equation}
Variation with respect to $j$ gives
\begin{equation}
 j=-\rho_x+2\rho(1-\rho)p_x.
\label{sm:optimalcurrent}
\end{equation}
Eliminating $j$ and varying with respect to $\rho$ and $p$ yields
\begin{align}
 \rho_t
 &=
 \partial_x\!\left[\rho_x-2\rho(1-\rho)p_x\right],
\label{sm:SSEPrho}\\
 p_t
 &=
 -p_{xx}-(1-2\rho)p_x^2-\Lambda\delta(x).
\label{sm:SSEPp}
\end{align}
The fields approach their unperturbed values,
\begin{equation}
 \rho(x,t)\to\rho_0,\qquad p(x,t)\to0
 \quad (|x|\to\infty).
\label{sm:farBC}
\end{equation}
The final density is free, and therefore
\begin{equation}
 p(x,1)=0.
\label{sm:finalp}
\end{equation}
At $t=0$, variation of the initial entropy gives
\begin{equation}
 p(x,0)
 =
 \ln\frac{\rho(x,0)}{1-\rho(x,0)}
 -
 \ln\frac{\rho_0}{1-\rho_0}.
\label{sm:annealedBC}
\end{equation}
Equations~\eqref{sm:SSEPrho}--\eqref{sm:annealedBC} form a boundary-value
problem with conditions at $t=0$ and $t=1$; its solution determines the
biased optimal history.

The Hamiltonian density without the local-time-bias term is
\begin{equation}
 h_0=-\rho_xp_x+\rho(1-\rho)p_x^2.
\label{sm:h0}
\end{equation}
Including the local-time bias gives the Hamiltonian
\begin{equation}
 \mathcal H_\Lambda
 =
 \int_{\RR}h_0\,\dd x+\Lambda\rho(0,t).
\label{sm:Htilted}
\end{equation}
Equations~\eqref{sm:SSEPrho} and \eqref{sm:SSEPp} are Hamilton's
equations generated by $\mathcal H_\Lambda$.  Because
$\mathcal H_\Lambda$ has no explicit time dependence, it is conserved along
the optimal history.

\subsection{Why the optimal history is mirror-symmetric}
\label{sm:sec-mirror}

Reflection invariance of the problem alone would not exclude a pair of
symmetry-broken optimal histories.  Their absence follows instead from the
convexity of the original MFT variational problem in the density and current.
At fixed $\Lambda$, this problem is equivalent to minimizing
\begin{equation}
 \mathcal J_\Lambda[\rho,j]
 =\mathcal I_{\rm in}+\mathcal I_{\rm dyn}-\Lambda R
\label{sm:JLambda}
\end{equation}
over histories satisfying the continuity equation and the boundary
conditions.  The same argument applies at fixed $R$, where the last term is
absent and the constraint on $R$ is linear.

For any admissible history, define its reflection by
\begin{equation}
 \rho^{\rm r}(x,t)=\rho(-x,t),\qquad
 j^{\rm r}(x,t)=-j(-x,t),
\label{sm:reflectedhistory}
\end{equation}
and form the symmetrized history
\begin{equation}
 \rho_{\rm s}=\frac{\rho+\rho^{\rm r}}{2},\qquad
 j_{\rm s}=\frac{j+j^{\rm r}}{2}.
\label{sm:symmetrizedhistory}
\end{equation}
It obeys the continuity equation and all boundary conditions.  Moreover,
$\rho_{\rm s}(0,t)=\rho(0,t)$, so it has exactly the same local time $R$.

The initial-cost density in Eq.~\eqref{sm:Iin} is strictly convex, since its
second derivative with respect to $\rho$ is $1/[\rho(1-\rho)]$.  The
dynamical-cost density is also convex, as can be seen from
\begin{equation}
 \frac{(j+\rho_x)^2}{4\rho(1-\rho)}
 =\frac14\left[
 \frac{(j+\rho_x)^2}{\rho}
 +\frac{(j+\rho_x)^2}{1-\rho}
 \right].
\label{sm:convexdensity}
\end{equation}
Each term on the right has the form $y^2/z$ with $z>0$, which is jointly
convex in $y$ and $z$.  Because differentiation and addition are linear
operations, the full dynamical functional is convex in $(\rho,j)$.
Jensen's inequality therefore gives
\begin{equation}
 \mathcal J_\Lambda[\rho_{\rm s},j_{\rm s}]
 \leq \frac12\left(
 \mathcal J_\Lambda[\rho,j]
 +\mathcal J_\Lambda[\rho^{\rm r},j^{\rm r}]
 \right)
 =\mathcal J_\Lambda[\rho,j].
\label{sm:symmetrizationinequality}
\end{equation}
Thus every asymmetric history has a mirror-symmetric competitor with the same
$R$ and no larger cost.  In particular, a family of asymmetric solutions
cannot have a smaller action than the symmetric optimum.

For a finite-$\Lambda$ solution satisfying $0<\rho<1$, the inequality is
strict for a genuinely asymmetric history.  Indeed, equality in both
convexity inequalities requires
$\rho(x,t)=\rho(-x,t)$ and
$j(x,t)+\rho_x(x,t)=-[j(-x,t)+\rho_x(-x,t)]$ wherever $j+\rho_x$ is
nonzero.  Where $j+\rho_x$ vanishes, the continuity equation reduces
to the deterministic diffusion equation, which cannot generate an asymmetry
from symmetric initial and boundary data.  Strict convexity of the initial
cost also excludes an asymmetric initial profile.  Hence a degenerate pair of
asymmetric minimizing histories is excluded as well.

We conclude that
\begin{equation}
 \rho(x,t)=\rho(-x,t),\qquad j(x,t)=-j(-x,t).
\label{sm:rhojparity}
\end{equation}
Finally, Eq.~\eqref{sm:optimalcurrent} gives
$j+\rho_x=2\rho(1-\rho)p_x$.  Therefore $p_x$ is odd and, with the far-field
condition in Eq.~\eqref{sm:farBC}, $p$ is even.  This proves all mirror-symmetry
relations used below.

\section{Terminal corner layer}
\label{sm:sec-virial}

End Matter, Appendix~A, derives the virial identity by applying a spatial
dilation to the optimal history.  The only technical point omitted there
is the terminal corner-layer calculation, which we now give.

\subsection{Terminal corner layer}

Although $p(x,1)=0$, the point source generates a narrow corner layer near
$x=0,t=1$.  We now show that this layer makes a contribution to the spatial
integral of the Hamiltonian density $h_0$ without the local-time-bias term
that vanishes as $t\to1^-$.  Put
\begin{equation}
 \tau=1-t.
\label{sm:tau}
\end{equation}
Integration of Eq.~\eqref{sm:SSEPp} through the origin and reflection
symmetry give
\begin{equation}
 p_x(0^+,t)=-\frac{\Lambda}{2},\qquad
 p_x(0^-,t)=\frac{\Lambda}{2}.
\label{sm:pxtraces}
\end{equation}
On the right half-line, the leading terminal-layer problem is
\begin{equation}
 p_\tau=p_{xx}+(1-2\rho)p_x^2,\qquad
 p(x,0)=0,\qquad p_x(0,\tau)=-\frac{\Lambda}{2}.
\label{sm:terminalproblem}
\end{equation}
The inner scale is $x=O(\sqrt{\tau})$.  On this scale,
$p_{xx}=O(\tau^{-1/2})$, whereas $p_x^2=O(1)$, so the nonlinear term is
subleading.  The leading heat-equation solution gives
\begin{equation}
 p_x(x,1-\tau)
 =
 -\frac{\Lambda}{2}\,\erfc\!\left(\frac{x}{2\sqrt{\tau}}\right)
 +O(\sqrt{\tau}),\qquad x>0.
\label{sm:pxinner}
\end{equation}
Therefore
\begin{align}
 \int_{\RR}p_x^2\,\dd x
 &=
 \Lambda^2\sqrt{\tau}
 \int_0^\infty\erfc^2z\,\dd z+o(\sqrt{\tau})
\nonumber\\
 &=
 \Lambda^2\frac{2-\sqrt2}{\sqrt{\pi}}\sqrt{\tau}
 +o(\sqrt{\tau}).
\label{sm:px2inner}
\end{align}
It follows that
\begin{equation}
 \int_{\RR}\rho(1-\rho)p_x^2\,\dd x=O(\sqrt{\tau}).
\label{sm:nonlinearHvanish}
\end{equation}
For the optimal history obtained by continuation from the unbiased
solution $\rho=\rho_0$, $p=0$ at $\Lambda=0$, $\rho_x$ remains bounded
in this layer.
The matching condition at the origin derived below gives
$\rho_x(0^\pm,t)=\mp\Lambda\rho(0,t)[1-\rho(0,t)]$, so
\begin{equation}
 \int_{\RR}\rho_xp_x\,\dd x=O(\sqrt{\tau}).
\label{sm:crossHvanish}
\end{equation}
Thus
\begin{equation}
 \int_{\RR}h_0(x,1-\tau)\,\dd x\longrightarrow0
 \qquad(\tau\to0^+).
\label{sm:Hbulkvanish}
\end{equation}
The singular field in the corner layer is $p_{xx}$, not $p_x$, and
$h_0$ contains only $p_x$ and $p_x^2$.

Define
\begin{equation}
 r(\Lambda)=\rho(0,1;\Lambda).
\label{sm:rdef}
\end{equation}
Equation~\eqref{sm:Hbulkvanish} reduces the conserved Hamiltonian at the
terminal endpoint to
\begin{equation}
 \mathcal H_\Lambda=\Lambda r(\Lambda).
\label{sm:Hterminal}
\end{equation}
Combining this result with the relation
$\mathcal H_\Lambda=(\mu+\Lambda R)/2$ derived in End Matter,
Appendix~A, yields the virial identity
\begin{equation}
 \mu(\Lambda)+\Lambda R(\Lambda)=2\Lambda r(\Lambda).
\label{sm:virial}
\end{equation}
This is Eq.~(36) of End Matter, Appendix~A.  The remaining large-deviation
quantities are reconstructed from $r(\Lambda)$ through Eqs.~(13) and (14) of
the Letter.

\section{MMS transformation and the integrable point defect}
\label{sm:sec-defect}

Away from the origin, define the auxiliary field $\phi$ and the MMS fields
by the transformation of Mallick, Moriya, and Sasamoto~\cite{MMS2022s},
\begin{align}
 \phi_x&=(1-2\rho)p_x,\qquad \phi(-\infty,t)=0,
\label{sm:phix}\\
 U&=e^{-\phi}\left[\rho_x-\rho(1-\rho)p_x\right],
\label{sm:Udef}\\
 V&=-e^\phi p_x.
\label{sm:Vdef}
\end{align}
On each half-line they satisfy the AKNS equations
\begin{equation}
 U_t=U_{xx}-2U^2V,\qquad
 V_t=-V_{xx}+2UV^2.
\label{sm:AKNS}
\end{equation}

A Lax pair $L,M$ compatible with Eq.~\eqref{sm:AKNS} is
given by~\cite{AblowitzSegur1981s}
\begin{align}
 \Psi_x&=L\Psi,\qquad
 L=
 \begin{pmatrix}
 -\ii k&V\\ U&\ii k
 \end{pmatrix},
\label{sm:LaxL}\\
 \Psi_t&=M\Psi,\qquad
 M=
 \begin{pmatrix}
 2k^2+UV&2\ii kV-V_x\\
 2\ii kU+U_x&-2k^2-UV
 \end{pmatrix}.
\label{sm:LaxM}
\end{align}
Here $\Psi$ is a two-component auxiliary vector and $k$ is the spectral
parameter.  The compatibility condition $\Psi_{xt}=\Psi_{tx}$,
equivalently the zero-curvature equation
$L_t-M_x+[L,M]=0$, reproduces Eq.~\eqref{sm:AKNS}.

\subsection{Matching conditions at the origin}

Let
\begin{equation}
 \rho_\star(t)=\rho(0,t),\quad
 g_\star=\rho_\star(1-\rho_\star),\quad
 m_\star=1-2\rho_\star,\quad
 E(t)=e^{\phi(0,t)}.
\label{sm:defectvars}
\end{equation}
Integration of Eq.~\eqref{sm:SSEPp} across the source gives
\begin{equation}
 p_x(0^+,t)-p_x(0^-,t)=-\Lambda.
\label{sm:pxjump}
\end{equation}
As proved in Sec.~\ref{sm:sec-mirror}, reflection symmetry makes $\rho$ and
$p$ even.  Therefore the jump condition gives the traces in
Eq.~\eqref{sm:pxtraces}.
The particle current
\begin{equation}
 j=-\rho_x+2\rho(1-\rho)p_x
\label{sm:physicalcurrent}
\end{equation}
is continuous across the origin.  Reflection symmetry makes it odd, hence
$j(0^\pm,t)=0$, and
\begin{equation}
 \rho_x(0^\pm,t)=\mp\Lambda g_\star.
\label{sm:rhoxtraces}
\end{equation}
Equations~\eqref{sm:Udef} and \eqref{sm:Vdef} then give
\begin{equation}
 V_\pm=\pm\frac{\Lambda E}{2},\qquad
 U_\pm=\mp\frac{\Lambda g_\star}{2E}.
\label{sm:UVtraces}
\end{equation}
These are the matching conditions in Eq.~(20) of the Letter.

\subsection{Defect matrix}

In the integrable-defect formulation~\cite{Caudrelier2008s}, one seeks a
matrix $\mathcal D(t;k)$ relating the auxiliary vectors on the two sides of
the origin,
\begin{equation}
 \Psi(0^+,t;k)=\mathcal D(t;k)\Psi(0^-,t;k).
\label{sm:Psisew}
\end{equation}
For this relation to be preserved by the temporal equation
$\Psi_t=M\Psi$, the matrix must satisfy
\begin{equation}
 \mathcal D_t=M_+\mathcal D-\mathcal D M_-,
 \qquad M_\pm=M(0^\pm,t;k).
\label{sm:defectgauge}
\end{equation}

We first calculate the matrices $M_\pm$.  Define the finite one-sided
derivatives
\begin{equation}
 q(t)=-p_{xx}(0^\pm,t),\qquad h(t)=\rho_{xx}(0^\pm,t).
\label{sm:defect-qh}
\end{equation}
They are equal on the two sides because $p_{xx}$ and $\rho_{xx}$ are even.
Differentiating the definitions of $U$ and $V$, and using
Eqs.~\eqref{sm:pxtraces} and \eqref{sm:rhoxtraces}, gives
\begin{equation}
 V_{x,+}=V_{x,-}
 =E\left(q-\frac{m_\star\Lambda^2}{4}\right),
\label{sm:defect-Vx}
\end{equation}
and
\begin{equation}
 U_{x,+}=U_{x,-}
 =
 \frac{h+g_\star q-3m_\star g_\star\Lambda^2/4}{E}.
\label{sm:defect-Ux}
\end{equation}
Substitution of Eqs.~\eqref{sm:UVtraces}, \eqref{sm:defect-Vx}, and
\eqref{sm:defect-Ux} into Eq.~\eqref{sm:LaxM} gives
\begin{equation}
 M_\pm=2k^2\sigma_3+M_0\pm\ii k\mathcal N,
\label{sm:defect-Mpm}
\end{equation}
where
\begin{equation}
 \sigma_3=
 \begin{pmatrix}
 1&0\\0&-1
 \end{pmatrix},
 \qquad
 \mathcal N=
 \begin{pmatrix}
 0&\Lambda E\\
 -\Lambda g_\star/E&0
 \end{pmatrix},
\label{sm:defect-sigmaN}
\end{equation}
and
\begin{equation}
 M_0=
 \begin{pmatrix}
 -g_\star\Lambda^2/4
 &-E(q-m_\star\Lambda^2/4)
 \\[1mm]
 (h+g_\star q-3m_\star g_\star\Lambda^2/4)/E
 &g_\star\Lambda^2/4
 \end{pmatrix}.
\label{sm:defect-Mzero}
\end{equation}

Equation~\eqref{sm:defect-Mpm} shows that $M_+-M_-=2\ii k\mathcal N$.
The simplest rational form consistent with Eq.~\eqref{sm:defectgauge} and
tending to $I$ as $|k|\to\infty$ is therefore
\begin{equation}
 \mathcal D(t;k)=I+\frac{\mathcal C(t)}{2\ii k}.
\label{sm:Ddef}
\end{equation}
Substitution of Eqs.~\eqref{sm:defect-Mpm} and \eqref{sm:Ddef} into
Eq.~\eqref{sm:defectgauge} gives
\begin{equation}
 \frac{\mathcal C_t}{2\ii k}
 =2\ii k\mathcal N-\ii k[\sigma_3,\mathcal C]
 +\frac12\{\mathcal N,\mathcal C\}
 +\frac{[M_0,\mathcal C]}{2\ii k}.
\label{sm:defect-expansion}
\end{equation}
Because the left-hand side contains only $k^{-1}$, the terms proportional to
$k$ and independent of $k$ require
\begin{equation}
 [\sigma_3,\mathcal C]=2\mathcal N,
 \qquad \{\mathcal N,\mathcal C\}=0.
\label{sm:defect-algebra}
\end{equation}
Only at this point do we need the individual entries of $\mathcal C$.  Write
\begin{equation}
 \mathcal C=\begin{pmatrix}a&b\\c&d\end{pmatrix}.
\label{sm:defect-Cgeneral}
\end{equation}
Equation~\eqref{sm:defect-algebra} determines
$b=\Lambda E$, $c=\Lambda g_\star/E$, and $d=-a$.  The coefficient of
$k^{-1}$ in Eq.~\eqref{sm:defect-expansion} gives the remaining matrix
equation
\begin{equation}
 \mathcal C_t=[M_0,\mathcal C].
\label{sm:defect-reduced}
\end{equation}

The local evolution at the origin now determines $a$.  Equation~\eqref{sm:SSEPrho}
evaluated at $0^+$ gives
\begin{equation}
 (m_\star)_t
 =-2h+2m_\star g_\star\Lambda^2-4g_\star q.
\label{sm:defect-mt}
\end{equation}
Furthermore, differentiating $\phi_x=(1-2\rho)p_x$ with respect to time
and using the MFT equations away from the origin gives
\begin{equation}
 \phi_t
 =
 (1-2\rho)_x p_x-(1-2\rho)p_{xx}
 +\frac{1-3(1-2\rho)^2}{2}p_x^2,
\label{sm:defect-phit}
\end{equation}
when evaluated at the origin.  Hence
\begin{equation}
 \frac{E_t}{E}
 =
 m_\star q-
 \frac{2g_\star+m_\star^2}{4}\Lambda^2.
\label{sm:defect-Et}
\end{equation}
Using Eqs.~\eqref{sm:defect-mt} and \eqref{sm:defect-Et}, the diagonal and
upper-right entries of Eq.~\eqref{sm:defect-reduced} reduce to
\begin{equation}
 \frac{\dd}{\dd t}\left(a-\frac{\Lambda m_\star}{2}\right)=0,
 \qquad
 \left(a-\frac{\Lambda m_\star}{2}\right)
 \left(q-\frac{m_\star\Lambda^2}{4}\right)=0.
\label{sm:defect-aconditions}
\end{equation}
The first relation says that $a-\Lambda m_\star/2$ is an integration
constant.  For generic $\Lambda$, the second factor in the second relation is
not identically zero, so this integration constant vanishes; the same result
at any exceptional parameter value follows by continuity in $\Lambda$.
Hence $a=\Lambda m_\star/2$, and
\begin{equation}
 \mathcal C(t)
 =
 \frac{\Lambda}{2}
 \begin{pmatrix}
 m_\star&2E\\
 2g_\star E^{-1}&-m_\star
 \end{pmatrix}.
\label{sm:Cdefect}
\end{equation}
The lower-left entry of Eq.~\eqref{sm:defect-reduced} then follows from
$g_\star=(1-m_\star^2)/4$.  Thus every power of $k$ in
Eq.~\eqref{sm:defectgauge} is satisfied.
Equations~\eqref{sm:Ddef} and \eqref{sm:Cdefect} give Eq.~(22) of the
Letter.  Thus the local-time source is an integrable AKNS point defect: the
matrix $\mathcal D$ joins the two half-line auxiliary problems in a way
compatible with their time evolution.

\section{Time reversal symmetry}
\label{sm:sec-time-reversal}

For the annealed equilibrium initial condition, detailed balance gives the MFT
time-reversal transformation
\begin{align}
 \widetilde\rho(x,t)&=\rho(x,1-t),
\label{sm:rhoti}\\
 \widetilde p(x,t)
 &=
 F'(\widetilde\rho)-F'(\rho_0)-p(x,1-t),
\label{sm:pti}
\end{align}
where
\begin{equation}
 F(\rho)=\rho\ln\rho+(1-\rho)\ln(1-\rho).
\label{sm:F}
\end{equation}
The temporal boundary conditions are interchanged by this transformation.
Indeed, at $t=1$, Eq.~\eqref{sm:annealedBC} gives
$\widetilde p(x,1)=0$, whereas at $t=0$, Eq.~\eqref{sm:finalp} gives
\begin{equation}
 \widetilde p(x,0)
 =F'[\widetilde\rho(x,0)]-F'(\rho_0),
\label{sm:reversedinitialBC}
\end{equation}
which is the annealed initial condition for the transformed fields.
The observable~\eqref{sm:R} is also invariant under $t\mapsto1-t$.

It remains to exclude a time-asymmetric history with lower action.  In
density-current variables, the reversed history is
\begin{equation}
 \rho^{\rm T}(x,t)=\rho(x,1-t),\qquad
 j^{\rm T}(x,t)=-j(x,1-t).
\label{sm:reversedhistory}
\end{equation}
Detailed balance makes the total annealed cost
$\mathcal I_{\rm in}+\mathcal I_{\rm dyn}$ invariant under this
transformation.  The average of a history and its time reverse obeys the
continuity equation, has the same $R$, and is time symmetric.  Joint
convexity of the total cost, proved in Sec.~\ref{sm:sec-convexity}, shows
that this average has no larger cost.  Thus a time-asymmetric branch cannot
have a smaller action than the time-symmetric solution.  For regular
finite-$\Lambda$ histories with $0<\rho<1$, equality in the convexity
inequality requires the history itself to be time symmetric.  Therefore
\begin{equation}
 \rho(x,t)=\rho(x,1-t).
\label{sm:rhotimerev}
\end{equation}
In particular,
\begin{equation}
 \rho(x,0)=\rho(x,1).
\label{sm:endrhoeq}
\end{equation}

At $t=0$, Eq.~\eqref{sm:annealedBC} gives
\begin{equation}
 p_x(x,0)
 =
 \frac{\rho_x(x,0)}
 {\rho(x,0)[1-\rho(x,0)]},
\label{sm:px0}
\end{equation}
and hence
\begin{equation}
 U(x,0)=0.
\label{sm:U0}
\end{equation}
Furthermore,
\begin{equation}
 \phi_x(x,0)
 =
 \partial_x\ln\{\rho(x,0)[1-\rho(x,0)]\}.
\label{sm:phi0}
\end{equation}
Writing
\begin{equation}
 g_0=\rho_0(1-\rho_0),
\label{sm:g0}
\end{equation}
the convention $\phi(-\infty,t)=0$ gives
\begin{equation}
 e^{\phi(x,0)}
 =
 \frac{\rho(x,0)[1-\rho(x,0)]}{g_0},
\label{sm:E0}
\end{equation}
and therefore
\begin{equation}
 V(x,0)=-\frac{\rho_x(x,0)}{g_0}.
\label{sm:V0}
\end{equation}

At $t=1$, $p=0$, so $p_x=0$ and we choose the spatially constant value of
$\phi$ to be zero.  Thus
\begin{equation}
 V(x,1)=0,\qquad U(x,1)=\rho_x(x,1).
\label{sm:UV1}
\end{equation}
Using Eq.~\eqref{sm:endrhoeq}, the endpoint fields obey
\begin{equation}
 V(x,0)=-\frac{U(x,1)}{g_0}.
\label{sm:triangularrelation}
\end{equation}
The matrix $L$ is therefore upper triangular at $t=0$ and lower triangular
at $t=1$.

\section{Solution of the scalar Wiener--Hopf problem}
\label{sm:sec-WH}

End Matter, Appendix~B, derives the scalar equation from the triangular
transfer matrices and the defect matrix.  Here we take that equation as
our starting point and solve it.  For convenience, we recall the definitions
and some properties of the half-line transforms of the terminal field,
\begin{align}
 B_+(k)&=\int_0^\infty U(x,1)e^{-2\ii kx}\,\dd x,
\label{sm:Bplus}\\
 B_-(k)&=\int_{-\infty}^0 U(x,1)e^{-2\ii kx}\,\dd x.
\label{sm:Bminus}
\end{align}
The function $B_+$ is analytic for $\operatorname{Im}k<0$, whereas $B_-$
is analytic for $\operatorname{Im}k>0$.  Because $U(x,1)=\rho_x(x,1)$ is
real and odd,
\begin{equation}
 B_-(k)=-B_+(-k).
\label{sm:Bsym}
\end{equation}
Writing $g_0=\rho_0(1-\rho_0)$, $r=r(\Lambda)$, and $m=1-2r$, the
resulting factorization is
\begin{equation}
 \left[2\ii k-\frac{\Lambda m}{2}+\Lambda B_+(k)\right]
 \left[2\ii k+\frac{\Lambda m}{2}+\Lambda B_-(k)\right]
 =
 -4k^2-\frac{\Lambda^2}{4}+g_0\Lambda^2e^{-4k^2}.
\label{sm:masterfactor}
\end{equation}
This is Eq.~(25) of the Letter.  The unknown endpoint density has
disappeared from the right-hand side because
$(1-2r)^2+4r(1-r)=1$.  This cancellation is crucial: the function to be
factorized depends only on $\rho_0$ and $\Lambda$.

\subsection{Zeros connected to the unbiased solution}

Introduce the equilibrium-density asymmetry
\begin{equation}
 m_0=1-2\rho_0.
\label{sm:m0}
\end{equation}
As a function of the spectral parameter, the right-hand side of
Eq.~\eqref{sm:masterfactor} is
\begin{equation}
 D_\Lambda(k)=(2\ii k)^2-\frac{\Lambda^2}{4}
 +g_0\Lambda^2e^{(2\ii k)^2}.
\label{sm:Dk}
\end{equation}
Its zeros satisfy
\begin{equation}
 (2\ii k)^2-\frac{\Lambda^2}{4}
 +g_0\Lambda^2e^{(2\ii k)^2}=0.
\label{sm:zeroeq}
\end{equation}
If $u=\Lambda^2/4-(2\ii k)^2$, then
$ue^u=g_0\Lambda^2e^{\Lambda^2/4}$, and the complete zero set is
\begin{equation}
 (2\ii k)^2=\frac{\Lambda^2}{4}
 -W_n\!\left(g_0\Lambda^2e^{\Lambda^2/4}\right),
 \qquad n\in\mathbb Z.
\label{sm:allzeros}
\end{equation}
Here $W_n$ denotes the $n$th branch of the Lambert $W$ function.  The pair
continuously connected to the unbiased solution is
$2\ii k=\pm\alpha$, where
\begin{equation}
 \alpha^2(\Lambda)
 =
 \frac{\Lambda^2}{4}
 -
 W_0\!\left[
 g_0\Lambda^2e^{\Lambda^2/4}
 \right].
\label{sm:alpha}
\end{equation}
Its sign is fixed by
\begin{equation}
 \frac{\alpha(\Lambda)}{\Lambda}
 \longrightarrow\frac{m_0}{2}
 \qquad(\Lambda\to0).
\label{sm:alphasign}
\end{equation}
Equivalently,
\begin{equation}
 \alpha^2
 =
 \frac{\Lambda^2}{4}
 \left[1-4\rho_0(1-\rho_0)e^{\alpha^2}\right].
\label{sm:alphaimplicit}
\end{equation}

For real $k$,
\begin{equation}
 -D_\Lambda(k)
 =
 4k^2+\frac{\Lambda^2}{4}
 \left[1-4\rho_0(1-\rho_0)e^{-4k^2}\right]
 \geq4k^2+\frac{\Lambda^2m_0^2}{4}>0
\label{sm:Dpositive}
\end{equation}
for $\rho_0\neq1/2$ and finite nonzero $\Lambda$.  Thus no zero crosses
the real $k$ axis.
The remaining zeros generated by $W_n$, $n\neq0$, occur in
symmetry-related complex quartets.  As $\Lambda\to0$ their absolute values
diverge, so they do not contribute to the solution obtained continuously
from zero bias.  Consequently, no additional factors associated with
these zeros appear in this solution.

\subsection{Wiener--Hopf factorization and endpoint density}

Define
\begin{equation}
 \mathcal G(k;\Lambda)
 =
 \frac{
 4k^2+\dfrac{\Lambda^2}{4}
 \left[1-4\rho_0(1-\rho_0)e^{-4k^2}\right]
 }{
 4k^2+\alpha^2(\Lambda)
 }.
\label{sm:Gdef}
\end{equation}
On the real axis, $\mathcal G>0$, and
$\mathcal G\to1$ as $|k|\to\infty$.  Set
\begin{align}
 F_-(k)&=2\ii k-\frac{\Lambda m}{2}+\Lambda B_+(k),
\label{sm:Fminus}\\
 F_+(k)&=2\ii k+\frac{\Lambda m}{2}+\Lambda B_-(k).
\label{sm:Fplus}
\end{align}
The first function is analytic in the lower half-plane and the second in
the upper half-plane.  After extracting the zero pair connected to the
unbiased solution,
Eq.~\eqref{sm:masterfactor} becomes
\begin{equation}
 \frac{F_-(k)}{2\ii k-\alpha}
 \frac{F_+(k)}{2\ii k+\alpha}
 =
 \mathcal G(k;\Lambda),
\qquad k\in\RR.
\label{sm:RH}
\end{equation}
Because $\mathcal G$ is positive on the real axis and tends to $1$ at
infinity, its image does not wind around the origin.  The factor analytic
in the lower half-plane is therefore~\cite{Noble1958s}
\begin{equation}
 \frac{F_-(k)}{2\ii k-\alpha}
 =
 \exp\!\left[
 -\frac{1}{2\pi\ii}
 \int_{-\infty}^{\infty}
 \frac{\ln\mathcal G(q;\Lambda)}{q-k}\,\dd q
 \right],
\quad \operatorname{Im}k<0.
\label{sm:RHminus}
\end{equation}

Introduce
\begin{equation}
 J(\Lambda)
 =
 \int_{-\infty}^{\infty}\ln\mathcal G(k;\Lambda)\,\dd k.
\label{sm:Jdef}
\end{equation}
Expanding Eq.~\eqref{sm:RHminus} for large $k$ gives
\begin{equation}
 F_-(k)=2\ii k-\alpha+\frac{J(\Lambda)}{\pi}+O(k^{-1}).
\label{sm:Fminuslarge}
\end{equation}
On the other hand, Eq.~\eqref{sm:Fminus} and
$B_+(k)=O(k^{-1})$ give
\begin{equation}
 F_-(k)=2\ii k-\frac{\Lambda m}{2}+O(k^{-1}).
\label{sm:Fminusdefinitionlarge}
\end{equation}
Matching the constant terms yields
\begin{equation}
 \frac{\Lambda m}{2}=\alpha-\frac{J}{\pi}.
\label{sm:amatch}
\end{equation}
Since $m=1-2r$, the endpoint density is
\begin{equation}
 r(\Lambda)
 =
 \frac12-\frac{\alpha(\Lambda)}{\Lambda}
 +\frac{J(\Lambda)}{\pi\Lambda}.
\label{sm:rfinalcompact}
\end{equation}
Equivalently,
\begin{equation}
 r(\Lambda)=\frac12-\frac{\alpha(\Lambda)}{\Lambda}
 +\frac{1}{\pi\Lambda}\int_{\RR}
 \ln\!\left\{
 \frac{4k^2+\dfrac{\Lambda^2}{4}
 [1-4\rho_0(1-\rho_0)e^{-4k^2}]}
 {4k^2+\alpha^2(\Lambda)}
 \right\}\dd k.
\label{sm:rfinal}
\end{equation}
This is the central inverse-scattering result and coincides with Eq.~(29)
of the Letter.

\section{Complete statistics, limiting cases, and symmetries}
\label{sm:sec-statistics}

\subsection{Explicit parametric solution}

Substitution of Eq.~\eqref{sm:rfinalcompact} into
Eq.~(13) of the Letter gives
\begin{equation}
 \Lambda\mu(\Lambda)
 =
 \frac{\Lambda^2}{2}
 -2\int_0^\Lambda\alpha(\lambda)\,\dd\lambda
 +\frac{2}{\pi}\int_0^\Lambda J(\lambda)\,\dd\lambda.
\label{sm:muintermediate}
\end{equation}
Define
\begin{equation}
 K(\Lambda)=\int_0^\Lambda J(\lambda)\,\dd\lambda
\label{sm:KLambda}
\end{equation}
and
\begin{equation}
 \Delta(\Lambda)
 =
 \operatorname{arctanh}\!\left(\frac{2\alpha(\Lambda)}{\Lambda}\right)
 -
 \operatorname{arctanh}(m_0).
\label{sm:Deltadef}
\end{equation}
Equation~\eqref{sm:alphaimplicit} gives
\begin{equation}
 \int_0^\Lambda\alpha(\lambda)\,\dd\lambda
 =
 \Lambda\alpha(\Lambda)+2\Delta(\Lambda).
\label{sm:alphaIntegral}
\end{equation}
Therefore
\begin{equation}
 \mu(\Lambda)
 =
 \frac{\Lambda}{2}
 -2\alpha
 -\frac{4\Delta}{\Lambda}
 +\frac{2K}{\pi\Lambda}.
\label{sm:mufinal}
\end{equation}
Using Eq.~(14) of the Letter,
\begin{align}
 R(\Lambda)
 =
 \frac12
 +\frac{4\Delta}{\Lambda^2}
 +\frac{2J}{\pi\Lambda}
 -\frac{2K}{\pi\Lambda^2},
\label{sm:Rfinal}\\[1mm]
 s(\Lambda)
 =
 2\alpha
 +\frac{8\Delta}{\Lambda}
 +\frac{2J}{\pi}
 -\frac{4K}{\pi\Lambda}.
\label{sm:sfinal}
\end{align}
The physical rate function is the parametric curve
$\Lambda\mapsto[R(\Lambda),s(\Lambda)]$.  All apparent singularities at
$\Lambda=0$ are removable.

\subsection{Small-bias expansion}

For small $\Lambda$,
\begin{align}
 \alpha(\Lambda)
 &=
 \frac{m_0\Lambda}{2}
 \left[1-\frac{g_0\Lambda^2}{2}+O(\Lambda^4)\right],
\label{sm:alphasmall}\\
 J(\Lambda)
 &=
 \sqrt{\pi}\,g_0\Lambda^2+O(\Lambda^4).
\label{sm:Jsmall}
\end{align}
It follows that
\begin{align}
 r(\Lambda)
 &=
 \rho_0+\frac{g_0}{\sqrt{\pi}}\Lambda
 +\frac{g_0m_0}{4}\Lambda^2+O(\Lambda^3),
\label{sm:rsmall}\\
 \mu(\Lambda)
 &=
 \rho_0\Lambda
 +\frac{2g_0}{3\sqrt{\pi}}\Lambda^2
 +\frac{g_0m_0}{8}\Lambda^3+O(\Lambda^4),
\label{sm:musmall}\\
 R(\Lambda)
 &=
 \rho_0+\frac{4g_0}{3\sqrt{\pi}}\Lambda
 +\frac{3g_0m_0}{8}\Lambda^2+O(\Lambda^3).
\label{sm:Rsmall}
\end{align}
Hence
\begin{equation}
 \mu''(0)
 =
 \frac{4g_0}{3\sqrt{\pi}}
 =
 \frac{2\sigma_0}{3\sqrt{\pi}},
 \qquad \sigma_0=2g_0.
\label{sm:variance}
\end{equation}
This reproduces the annealed variance obtained previously for a general
diffusive lattice gas~\cite{SmithMeerson2024s}.

\subsection{Dilute random-walker limit}

For $\rho_0\to0$, keeping only the leading term in $\rho_0$,
Eqs.~\eqref{sm:alpha} and \eqref{sm:Jdef} give
\begin{align}
 \alpha(\Lambda)
 &=\frac{\Lambda}{2}
 \left(1-2\rho_0e^{\Lambda^2/4}\right)+O(\rho_0^2),
 \nonumber\\
 J(\Lambda)
 &=\pi\rho_0\Lambda e^{\Lambda^2/4}
 \operatorname{erf}\!\left(\frac{\Lambda}{2}\right)+O(\rho_0^2).
\label{sm:RWalphaJ}
\end{align}
Equation~\eqref{sm:rfinalcompact} then yields
\begin{equation}
 r_{\rm RW}(\Lambda)
 =
 \rho_0e^{\Lambda^2/4}
 \erfc\!\left(-\frac{\Lambda}{2}\right)
 +O(\rho_0^2).
\label{sm:rRW}
\end{equation}
Let
\begin{equation}
 \mathcal E_{\rm RW}(\Lambda)
 =
 e^{\Lambda^2/4}\erfc\!\left(-\frac{\Lambda}{2}\right).
\label{sm:ERW}
\end{equation}
Substituting Eq.~\eqref{sm:rRW} into Eqs.~(13) and (14) of the Letter, we
obtain, to leading order in $\rho_0$,
\begin{align}
 \mu_{\rm RW}(\Lambda)
 &=
 \frac{4\rho_0}{\Lambda}
 [\mathcal E_{\rm RW}(\Lambda)-1]
 -\frac{4\rho_0}{\sqrt{\pi}},
\label{sm:muRW}\\
 R_{\rm RW}(\Lambda)
 &=
 2\rho_0\mathcal E_{\rm RW}(\Lambda)
 +\frac{4\rho_0}{\sqrt{\pi}\Lambda}
 -\frac{4\rho_0}{\Lambda^2}
 [\mathcal E_{\rm RW}(\Lambda)-1],
\label{sm:RRW}\\
 s_{\rm RW}(\Lambda)
 &=
 2\rho_0\Lambda\mathcal E_{\rm RW}(\Lambda)
 +\frac{8\rho_0}{\sqrt{\pi}}
 -\frac{8\rho_0}{\Lambda}
 [\mathcal E_{\rm RW}(\Lambda)-1].
\label{sm:sRW}
\end{align}
These agree with the exact annealed random-walker
result~\cite{SmithMeerson2024s}.

\subsection{Strong bias and endpoint costs}

Equation~\eqref{sm:alphaimplicit} gives
\begin{equation}
 \alpha(\Lambda)
 =
 \sgn(\Lambda m_0)
 \sqrt{-\ln[4\rho_0(1-\rho_0)]}+O(\Lambda^{-2}).
\label{sm:alphalarge}
\end{equation}
Split the factorization integral as
\begin{equation}
 J(\Lambda)
 ={}
 \int_{\RR}\ln\frac{4k^2+\Lambda^2/4}{4k^2+\alpha^2}\,\dd k
 +\int_{\RR}\ln\!\left[1-\frac{\rho_0(1-\rho_0)\Lambda^2e^{-4k^2}}{4k^2+\Lambda^2/4}\right]\dd k.
\label{sm:Jsplit}
\end{equation}
The first integral is
\begin{equation}
 \frac{\pi}{2}|\Lambda|-\pi|\alpha|.
\label{sm:Jfirst}
\end{equation}
For the second one, dominated convergence and expansion of the logarithm
give
\begin{equation}
 \int_{\RR}\ln\{1-4\rho_0(1-\rho_0)e^{-4k^2}\}\,\dd k
 =
 -\frac{\sqrt{\pi}}{2}
 \Li_{3/2}[4\rho_0(1-\rho_0)].
\label{sm:polylogintegral}
\end{equation}
Therefore
\begin{equation}
 J(\Lambda)
 =
 \frac{\pi}{2}|\Lambda|
 -\pi\sqrt{-\ln[4\rho_0(1-\rho_0)]}
 -\frac{\sqrt{\pi}}{2}\Li_{3/2}[4\rho_0(1-\rho_0)]
 +O(\Lambda^{-2}).
\label{sm:Jlarge}
\end{equation}
One obtains
\begin{align}
 s(R=1)
 &=
 (1+\sgn m_0)\,2\sqrt{-\ln[4\rho_0(1-\rho_0)]}
 +\frac{\Li_{3/2}[4\rho_0(1-\rho_0)]}{\sqrt\pi},
\label{sm:s1general}\\
 s(R=0)
 &=
 (1-\sgn m_0)\,2\sqrt{-\ln[4\rho_0(1-\rho_0)]}
 +\frac{\Li_{3/2}[4\rho_0(1-\rho_0)]}{\sqrt\pi}.
\label{sm:s0general}
\end{align}
For $0<\rho_0<1/2$, these reduce to
\begin{align}
 s(0)
 &=
 \frac{\Li_{3/2}[4\rho_0(1-\rho_0)]}{\sqrt{\pi}},
\label{sm:s0}\\
 s(1)
 &=
 s(0)+4\sqrt{-\ln[4\rho_0(1-\rho_0)]}.
\label{sm:s1}
\end{align}
The two expressions are interchanged for $\rho_0>1/2$.

\subsection{Particle--hole symmetry}

Under $\rho\mapsto1-\rho$ and $\rho_0\mapsto1-\rho_0$, the observable
transforms as $R\mapsto1-R$.  Consequently,
\begin{align}
 \mu_{\rho_0}(\Lambda)
 &=
 \Lambda+\mu_{1-\rho_0}(-\Lambda),
\label{sm:muph}\\
 R_{\rho_0}(\Lambda)
 &=
 1-R_{1-\rho_0}(-\Lambda),
\label{sm:Rph}\\
 s_{\rho_0}(R)
 &=
 s_{1-\rho_0}(1-R).
\label{sm:sph}
\end{align}
These identities are manifest in the exact solution:
$4\rho_0(1-\rho_0)$ is invariant, whereas $m_0$ changes sign, and
\begin{equation}
r_{\rho_0}(\Lambda)
 =
 1-r_{1-\rho_0}(-\Lambda).
\label{sm:rph}
\end{equation}

\section{Relation to target survival on a half-line}
\label{sm:sec-survival}

\subsection{Exact factor of two and the result below half filling}

The endpoint $R=0$ has a direct microscopic interpretation.  Let
$S_{\rm hl}(T)$ be the survival probability of the SSEP on the positive
half-line in the presence of an absorbing wall at the origin, starting
from a Bernoulli equilibrium measure of density $\rho_0$.  On the full
line, $R=0$ requires the origin to be empty initially and no particle from
either side to enter it during the observation time.  Conditional on the
initial vacancy, the two half-lines evolve independently as long as this
event persists.  Therefore the exact finite-time relation is
\begin{equation}
 \mathbb P_{\rm full}(R=0)
 =
 (1-\rho_0)\,[S_{\rm hl}(T)]^2.
\label{sm:survivalfactorization}
\end{equation}
The factor $1-\rho_0$ does not contribute at order $\sqrt T$.  If
\begin{equation}
 S_{\rm hl}(T)\asymp
 \exp[-\sqrt T\,\theta_{\rm hl}(\rho_0)],
\label{sm:thetasurvivaldef}
\end{equation}
Eq.~\eqref{sm:survivalfactorization} gives
\begin{equation}
 s(0)=2\theta_{\rm hl}(\rho_0).
\label{sm:factor2}
\end{equation}

Grabsch \emph{et al.}~\cite{GrabschEtAl2024s} obtained, for
$0<\rho_0\leq1/2$,
\begin{equation}
 \theta_{\rm hl}(\rho_0)
 =
 \frac{\Li_{3/2}[4\rho_0(1-\rho_0)]}{2\sqrt\pi}.
\label{sm:Grabschtheta}
\end{equation}
Equations~\eqref{sm:factor2} and \eqref{sm:Grabschtheta} reproduce
Eq.~\eqref{sm:s0} exactly.  The factor-of-two difference between the
published half-line exponent and our full-line rate function is thus a
geometric factor, not a difference in normalization.  Grabsch \emph{et al.}
explicitly restricted Eq.~\eqref{sm:Grabschtheta} to
$\rho_0\leq1/2$, because the generating function used in their derivation
becomes nonanalytic before the survival limit when $\rho_0>1/2$.

\subsection{Continuation beyond half filling}

Sharma \emph{et al.}~\cite{SharmaEtAl2026} subsequently proposed a
continuation of the semi-infinite scaled cumulant generating function into
the high-density region.  In the absorbing-wall survival limit, their
continuation predicts
\begin{equation}
 \theta_{\rm Sh}(\rho_0)
 =\frac{\zeta(3/2)}{\sqrt\pi}
 -\frac{\Li_{3/2}[4\rho_0(1-\rho_0)]}{2\sqrt\pi},
 \qquad \rho_0>\frac12.
\label{sm:Sharmatheta}
\end{equation}
We now show that this expression is not the required analytic continuation
of the low-density result.

Analytic continuation of Eq.~\eqref{sm:Grabschtheta} through
$\rho_0=1/2$ gives
\begin{equation}
 \theta_{\rm ac}(\rho_0)
 =\frac{\zeta(3/2)}{2\sqrt\pi}
 +2\left(\rho_0-\frac12\right)
 -\frac{2\zeta(1/2)}{\sqrt\pi}
 \left(\rho_0-\frac12\right)^2
 +O\!\left[(\rho_0-1/2)^3\right].
\label{sm:Facexpansion}
\end{equation}
By contrast, Eq.~\eqref{sm:Sharmatheta} gives
\begin{equation}
 \theta_{\rm Sh}(\rho_0)
 =\frac{\zeta(3/2)}{2\sqrt\pi}
 +2\left(\rho_0-\frac12\right)
 +\frac{2\zeta(1/2)}{\sqrt\pi}
 \left(\rho_0-\frac12\right)^2
 +O\!\left[(\rho_0-1/2)^3\right].
\label{sm:Sharmaexpansion}
\end{equation}
The opposite signs of the quadratic terms show that the join proposed in
Ref.~\cite{SharmaEtAl2026} is continuously differentiable but is not the
analytic continuation of the low-density branch.

The domain of the transformation used in Ref.~\cite{SharmaEtAl2026}
shows where the erroneous continuation arises. For their directly solved
reference densities $(\rho_a,\rho_b)=(1/2,0)$, a real counting field restricts the
combination entering the scaled cumulant generating function to
$(e^\lambda-1)/2\geq-1/2$; in the absorbing-wall limit, this restriction
corresponds to $\rho_0\leq1/2$.  Their transformation to equal half-filled
boundary densities yields $\sinh^2(\lambda'/2)\geq0$ for a real transformed
counting field $\lambda'$.  Consequently, the real transformation does not
construct the high-density survival history with $\rho_0>1/2$; this region
must be reached by a separate analytic continuation. Convexity of the
scaled cumulant generating function does not determine this continuation.
The opposite quadratic terms in Eqs.~\eqref{sm:Facexpansion} and
\eqref{sm:Sharmaexpansion} show that the branch proposed in
Ref.~\cite{SharmaEtAl2026} does not provide it.

In our Wiener--Hopf solution the continuation is fixed instead by following
the signed zero $\alpha(\Lambda)$ continuously from zero bias,
\begin{equation}
 \alpha^2
 =\frac{\Lambda^2}{4}
 -W_0\!\left[\rho_0(1-\rho_0)\Lambda^2e^{\Lambda^2/4}\right],
 \qquad
 \frac{\alpha}{\Lambda}\longrightarrow\frac{1-2\rho_0}{2}.
\label{sm:survivalalphabranch}
\end{equation}
For $\rho_0>1/2$, the survival limit supplies the additional zero
contribution $2\sqrt{-\ln[4\rho_0(1-\rho_0)]}$ to each half-line action.
The resulting
half-line survival exponent is
\begin{equation}
 \theta_{\rm hl}(\rho_0)=
 \begin{cases}
 \dfrac{\Li_{3/2}[4\rho_0(1-\rho_0)]}{2\sqrt\pi},
 &0<\rho_0\leq1/2,\\[2mm]
 \dfrac{\Li_{3/2}[4\rho_0(1-\rho_0)]}{2\sqrt\pi}
 +2\sqrt{-\ln[4\rho_0(1-\rho_0)]},
 &1/2<\rho_0<1,
 \end{cases}
\label{sm:correcttheta}
\end{equation}
Together with Eq.~\eqref{sm:factor2}, this is identical to the full-line
result~\eqref{sm:s0general}, whereas Eq.~\eqref{sm:Sharmatheta}
disagrees with Eq.~\eqref{sm:correcttheta}.

\subsection{Independent microscopic check}

We tested the two high-density predictions by direct continuous-time
Monte Carlo simulations of the SSEP on a long half-line with an absorbing
wall.  The initial occupations were independent Bernoulli variables of
mean $\rho_0$, and a reflecting boundary was placed at a distance much
larger than $\sqrt{T}$.  To reduce the leading time-independent prefactor,
we estimated the exponent from two observation times,
\begin{equation}
 \widehat\theta=
 \frac{\ln S_{\rm hl}(T_1)-\ln S_{\rm hl}(T_2)}
 {\sqrt{T_2}-\sqrt{T_1}}.
\label{sm:thetaestimator}
\end{equation}
The results are shown in Table~\ref{sm:tab-survival} and plotted in
Fig.~\ref{sm:fig-survival-comparison}.  The uncertainties
shown are statistical only.  The low-density row checks the time and
diffusion normalization.  Above half filling, the data agree with
Eq.~\eqref{sm:correcttheta} and are incompatible with
Eq.~\eqref{sm:Sharmatheta}, especially at $\rho_0=0.8$.

\begin{figure}[ht]
\centering
\includegraphics[width=0.72\linewidth]{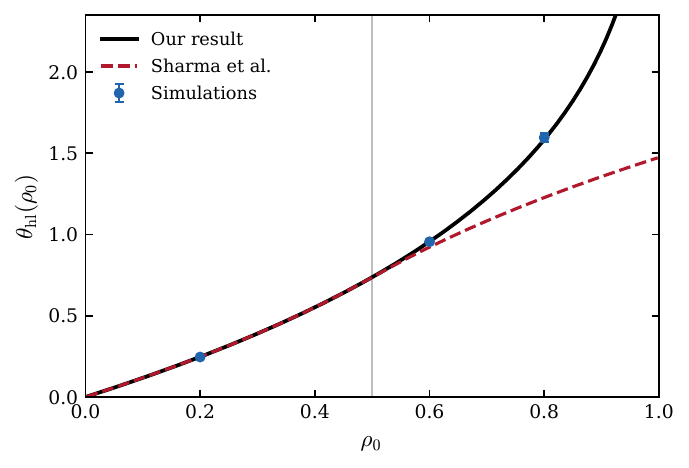}
\caption{Half-line survival exponent as a function of $\rho_0$.  The two
analytical predictions coincide for $\rho_0\leq1/2$ and separate above
half filling.  Symbols show the direct simulation estimates listed in
Table~\ref{sm:tab-survival}.}
\label{sm:fig-survival-comparison}
\end{figure}

\begin{table}[ht]
\centering
\caption{Half-line survival exponent from direct simulations and from the
two analytical predictions.  They coincide below half filling.}
\label{sm:tab-survival}
\begin{tabular}{ccccc}
\toprule
$\rho_0$ & $(T_1,T_2)$ & $\widehat\theta$
& Our result & Ref.~\cite{SharmaEtAl2026} \\
\midrule
$0.2$ & $(20,60)$ & $0.2460(8)$  & $0.2470$ & $0.2470$ \\
$0.6$ & $(20,80)$ & $0.9554(41)$ & $0.9558$ & $0.9222$ \\
$0.8$ & $(20,80)$ & $1.596(25)$  & $1.5831$ & $1.2269$ \\
\bottomrule
\end{tabular}
\end{table}

The factorization argument, the local expansion at the branch point, and
the microscopic simulations thus give the same conclusion: the
low-density result of Grabsch \emph{et al.} agrees with our $s(0)$ after
the exact factor of two is included, whereas the second branch proposed
by Sharma \emph{et al.} is not the analytic continuation needed for
$\rho_0>1/2$.

\section{Exact half filling}
\label{sm:sec-half}

At $\rho_0=1/2$,
\begin{equation}
 g_0=\frac14,\qquad m_0=0.
\label{sm:halfparams}
\end{equation}
The equation determining the selected zero becomes
\begin{equation}
 \alpha^2=\frac{\Lambda^2}{4}
 -W_0\!\left(\frac{\Lambda^2}{4}e^{\Lambda^2/4}\right)=0,
\label{sm:alphahalf}
\end{equation}
so the zero pair selected above collapses to a double zero at $k=0$.  The
factorization used for $\rho_0\neq1/2$ must therefore be modified at half
filling.

\subsection{Factorization after removing the zero at the origin}

At half filling, Eq.~\eqref{sm:masterfactor} reads
\begin{equation}
 F_-(k)F_+(k)=(2\ii k)^2-\frac{\Lambda^2}{4}
 +\frac{\Lambda^2}{4}e^{(2\ii k)^2}.
\label{sm:masterhalf}
\end{equation}
Near $k=0$ the right-hand side is
$[1+\Lambda^2/4](2\ii k)^2+O(k^4)$.  Each analytic factor has one zero at
the origin.
Indeed,
\begin{align}
 B_+(0)
 &=
 \int_0^\infty\rho_x(x,1)\,\dd x
 =\frac12-r,
\label{sm:Bplus0}\\
 B_-(0)
 &=
 \int_{-\infty}^0\rho_x(x,1)\,\dd x
 =r-\frac12,
\label{sm:Bminus0}
\end{align}
so $F_-(0)=F_+(0)=0$.  Write
\begin{equation}
 F_-(k)=2\ii k f_-(k),\qquad F_+(k)=2\ii k f_+(k).
\label{sm:Fhalffactored}
\end{equation}
Dividing Eq.~\eqref{sm:masterhalf} by $(2\ii k)^2$ gives the positive function
on the real axis
\begin{equation}
 \mathcal G_{1/2}(k;\Lambda)
 =
 1+\frac{\Lambda^2}{16k^2}
 (1-e^{-4k^2}).
\label{sm:Ghalf}
\end{equation}
The apparent singularity at $k=0$ is removable:
\begin{equation}
 \mathcal G_{1/2}(0;\Lambda)=1+\frac{\Lambda^2}{4}.
\label{sm:Ghalforigin}
\end{equation}
The factor analytic in the lower half-plane is
\begin{equation}
 f_-(k)
 =
 \exp\!\left[
 -\frac{1}{2\pi\ii}
 \int_{-\infty}^{\infty}
 \frac{\ln\mathcal G_{1/2}(q;\Lambda)}{q-k}\,\dd q
 \right],
\quad\operatorname{Im}k<0.
\label{sm:fminushalf}
\end{equation}
Define
\begin{equation}
 J_{1/2}(\Lambda)
 =
 \int_{-\infty}^{\infty}
 \ln\!\left[
 1+\frac{\Lambda^2}{16k^2}
 (1-e^{-4k^2})
 \right]\dd k.
\label{sm:Jhalf}
\end{equation}
Large-$k$ matching gives
\begin{equation}
 r_{1/2}(\Lambda)
 =
 \frac12+\frac{J_{1/2}(\Lambda)}{\pi\Lambda}.
\label{sm:rhalf}
\end{equation}

\subsection{SCGF, local time, and action}

Let
\begin{equation}
 K_{1/2}(\Lambda)
 =
 \int_0^\Lambda J_{1/2}(\lambda)\,\dd\lambda.
\label{sm:Khalf}
\end{equation}
Equations~(13) and (14) of the Letter give
\begin{align}
 \mu_{1/2}(\Lambda)
 =
 \frac{\Lambda}{2}
 +\frac{2K_{1/2}(\Lambda)}{\pi\Lambda},
\label{sm:muhalf}\\
 R_{1/2}(\Lambda)
 =
 \frac12
 +\frac{2J_{1/2}(\Lambda)}{\pi\Lambda}
 -\frac{2K_{1/2}(\Lambda)}{\pi\Lambda^2},
\label{sm:Rhalf}\\
 s_{1/2}(\Lambda)
 =
 \frac{2J_{1/2}(\Lambda)}{\pi}
 -\frac{4K_{1/2}(\Lambda)}{\pi\Lambda}.
\label{sm:shalf}
\end{align}
Because $J_{1/2}$ is even and $K_{1/2}$ is odd,
\begin{align}
 \mu_{1/2}(\Lambda)&=\Lambda+\mu_{1/2}(-\Lambda),
\label{sm:muhalfsym}\\
 R_{1/2}(-\Lambda)&=1-R_{1/2}(\Lambda),
\label{sm:Rhalfsym}\\
 s_{1/2}(R)&=s_{1/2}(1-R).
\label{sm:shalfsym}
\end{align}

For small bias,
\begin{equation}
 J_{1/2}(\Lambda)
 =
 \frac{\sqrt{\pi}}{4}\Lambda^2
 -
 \frac{\sqrt{\pi}}{24}(\sqrt2-1)\Lambda^4
 +O(\Lambda^6),
\label{sm:Jhalfsmall}
\end{equation}
which gives
\begin{equation}
 \mu_{1/2}(\Lambda)
 =
 \frac{\Lambda}{2}
 +\frac{\Lambda^2}{6\sqrt{\pi}}
 -
 \frac{\sqrt2-1}{60\sqrt{\pi}}\Lambda^4
 +O(\Lambda^6).
\label{sm:muhalfsmall}
\end{equation}
In particular,
\begin{equation}
 \mu_{1/2}''(0)=\frac{1}{3\sqrt{\pi}},
\label{sm:halfvariance}
\end{equation}
again reproducing the known variance.

For large $|\Lambda|$,
\begin{equation}
 J_{1/2}(\Lambda)
 =
 \frac{\pi}{2}|\Lambda|
 -
 \frac{\sqrt{\pi}}{2}\zeta\!\left(\frac32\right)
 +O(|\Lambda|^{-2}),
\label{sm:Jhalflarge}
\end{equation}
and the two endpoint costs are equal:
\begin{equation}
 s_{1/2}(0)=s_{1/2}(1)
 =
 \frac{\zeta(3/2)}{\sqrt{\pi}}.
\label{sm:halfendpoint}
\end{equation}

\subsection{Representative rate-function curves}

Figure~\ref{sm:fig-sR-four} shows the resulting rate function for four
representative equilibrium densities.  The curves for $\rho_0=0.1$,
$0.2$, and $0.4$ were calculated from the general parametric solution in
Sec.~\ref{sm:sec-statistics}; the curve for $\rho_0=1/2$ was calculated
from the separate half-filling formulas above.  Each curve has its minimum
$s=0$ at the typical value $R=\rho_0$.  At half filling the curve is
symmetric under $R\mapsto1-R$, as required by particle--hole symmetry.

\FloatBarrier

\begin{figure}[!ht]
\centering
\includegraphics[width=0.86\linewidth]{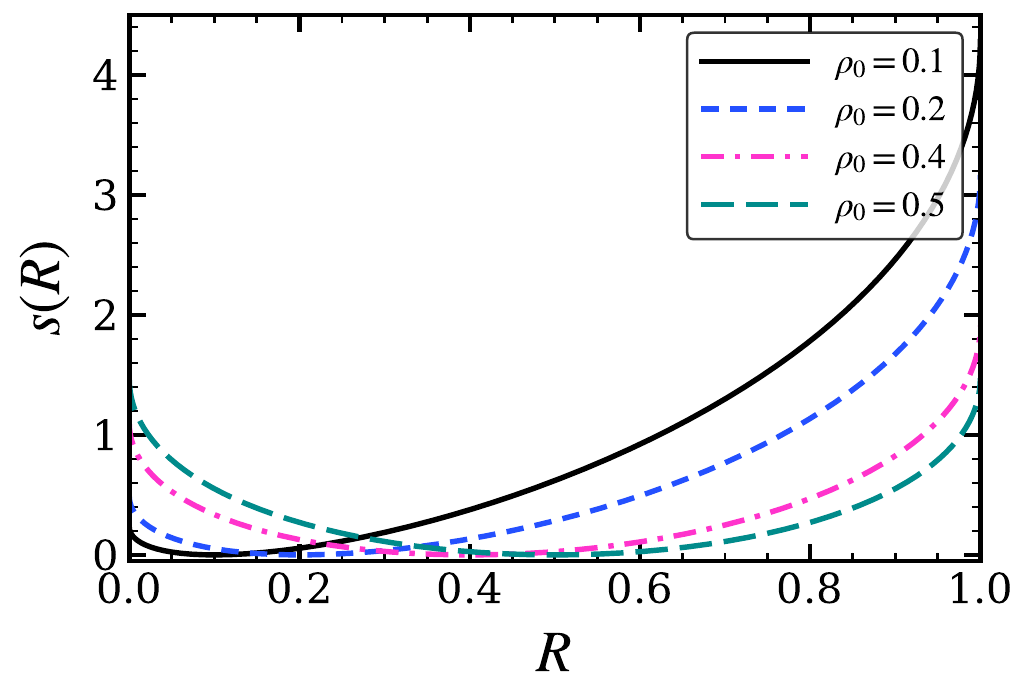}
\caption{Annealed SSEP local-time rate function $s(R)$ for
$\rho_0=0.1$, $0.2$, $0.4$, and $1/2$.  The first three curves follow
from the general parametric solution, whereas the $\rho_0=1/2$ curve uses
the separate half-filling factorization.}
\label{sm:fig-sR-four}
\end{figure}

\FloatBarrier

\section{Convexity and monotonicity}
\label{sm:sec-convexity}

The current-density representation~\eqref{sm:Idyn} also clarifies the
global structure of the solution.  Set
\begin{equation}
 y=j+\rho_x.
\label{sm:ydef}
\end{equation}
The local dynamical Lagrangian can be written as
\begin{equation}
 \mathcal L(\rho,y)
 =
 \frac{y^2}{4\rho(1-\rho)}
 =
 \frac14\left(\frac{y^2}{\rho}
 +\frac{y^2}{1-\rho}\right).
\label{sm:Lperspective}
\end{equation}
A direct calculation shows that $\mathcal L$ is jointly convex in
$(\rho,y)$ for $0<\rho<1$.  Denoting its Hessian with respect to
$(\rho,y)$ by $H_{\mathcal L}$, one finds
\begin{equation}
 \mathcal L_{yy}=\frac{1}{2\rho(1-\rho)}>0,
 \qquad
 \det H_{\mathcal L}
 =
 \frac{y^2}{4\rho^3(1-\rho)^3}\geq0.
\label{sm:HessL}
\end{equation}
The initial entropy density is strictly convex:
\begin{equation}
 \frac{\dd^2}{\dd\rho^2}
 \left[
 \rho\ln\frac{\rho}{\rho_0}
 +(1-\rho)\ln\frac{1-\rho}{1-\rho_0}
 \right]
 =
 \frac{1}{\rho(1-\rho)}>0.
\label{sm:Iinconvex}
\end{equation}
The total annealed action is therefore convex on the set of histories
satisfying the linear continuity equation.  Since $R[\rho]$ is linear, the
rate function obtained by minimizing over histories,
\begin{equation}
 s(R)=
 \inf_{\rho,j:\,R[\rho]=R}
 [\mathcal I_{\rm dyn}+\mathcal I_{\rm in}]
\label{sm:contraction}
\end{equation}
is convex, and so is its Legendre transform $\mu(\Lambda)$.

For the optimal history obtained by continuation from $\Lambda=0$, the
linearized boundary-value problem has no nonzero decaying solution with
zero eigenvalue within MFT.  Consequently,
\begin{equation}
 R'(\Lambda)=\mu''(\Lambda)>0
\label{sm:Rmonotone}
\end{equation}
for finite real $\Lambda$.  Together with the large-$|\Lambda|$ limits
$R(-\infty)=0$ and $R(+\infty)=1$, this shows that
\begin{equation}
 R:\RR\longrightarrow(0,1)
\label{sm:Rbijection}
\end{equation}
is one-to-one and onto.  Thus the parametric rate function generated by
this solution is globally single-valued.  Notice that $R(\Lambda)$ is
monotone, but need not itself be convex.

\section{Numerical verification and optimal profiles}
\label{sm:sec-numerics}

As an independent test, we solved the original MFT equations using the
standard Chernykh--Stepanov back-and-forth iteration algorithm~\cite{ChernykhStepanov2001}.
Reflection symmetry allows the computation to be performed on $x\geq0$.
The point source is imposed through the exact one-sided conditions
\begin{equation}
 p_x(0^+,t)=-\frac{\Lambda}{2},
\qquad
 \rho_x(0^+,t)
 =
 -\Lambda\rho(0,t)[1-\rho(0,t)].
\label{sm:numoriginBC}
\end{equation}
The second condition is equivalent to zero particle current at the origin.
At the remote boundary,
\begin{equation}
 \rho(x_{\max},t)=\rho_0,\qquad p(x_{\max},t)=0,
\label{sm:numfarBC}
\end{equation}
with $x_{\max}$ chosen sufficiently large.  The terminal and annealed conditions
are
\begin{equation}
 p(x,1)=0,\qquad
 \rho(x,0)
 =
 \frac{\rho_0e^{p(x,0)}}
 {1-\rho_0+\rho_0e^{p(x,0)}}.
\label{sm:numtimeBC}
\end{equation}

We discretized the equations on $0\leq x\leq x_{\max}$ using centered spatial
differences.  A ghost point enforces the first condition in
Eq.~\eqref{sm:numoriginBC}, while a conservative discretization of the
density equation enforces the second condition as zero flux.  The
method-of-lines systems were integrated adaptively in time; for larger
$|\Lambda|$, we used continuation from a previously converged solution.
The results below were obtained with $x_{\max}=8$ and $400$ spatial intervals.

The local time and action were evaluated directly:
\begin{align}
 R&=\int_0^1\rho(0,t)\,\dd t,
\label{sm:numR}\\
 s&=s_{\rm in}+s_{\rm dyn},
\label{sm:numstotal}\\
 s_{\rm in}
 &=
 \int_{\RR}\dd x\,
 \left[
 \rho(x,0)\ln\frac{\rho(x,0)}{\rho_0}
 +[1-\rho(x,0)]
 \ln\frac{1-\rho(x,0)}{1-\rho_0}
 \right],
\label{sm:numsin}\\
 s_{\rm dyn}
 &=
 \int_0^1\dd t\int_{\RR}\dd x\,
 \rho(1-\rho)p_x^2.
\label{sm:numsdyn}
\end{align}
Thus the numerical action does not use the virial identity or the
inverse-scattering formulas.

Representative numerical results for $\rho_0=0.1$ are listed in
Table~\ref{sm:table-numerics}.
\begin{table}[ht]
\caption{Direct Chernykh--Stepanov solutions for $\rho_0=0.1$.}
\label{sm:table-numerics}
\begin{tabular}{c@{\qquad}c@{\qquad}c}
\toprule
$\Lambda$&$R$&$s$\\
\midrule
$-2$&0.0315245&0.0517226\\
$-1$&0.0533398&0.0202828\\
1&0.200785&0.0565624\\
2&0.370092&0.315609\\
4&0.675135&1.20402\\
5&0.761041&1.59193\\
\bottomrule
\end{tabular}
\end{table}
They lie on the exact parametric rate function shown in the Letter.
Figure~\ref{sm:fig-profiles} shows the density profiles for $\rho_0=0.1$
and $\Lambda=5$ at $t=0$, $0.1$, and $0.5$; profiles at later times follow
from the time-reflection symmetry $\rho(x,t)=\rho(x,1-t)$.
\begin{figure}[t]
\centering
\includegraphics[width=0.72\linewidth]
{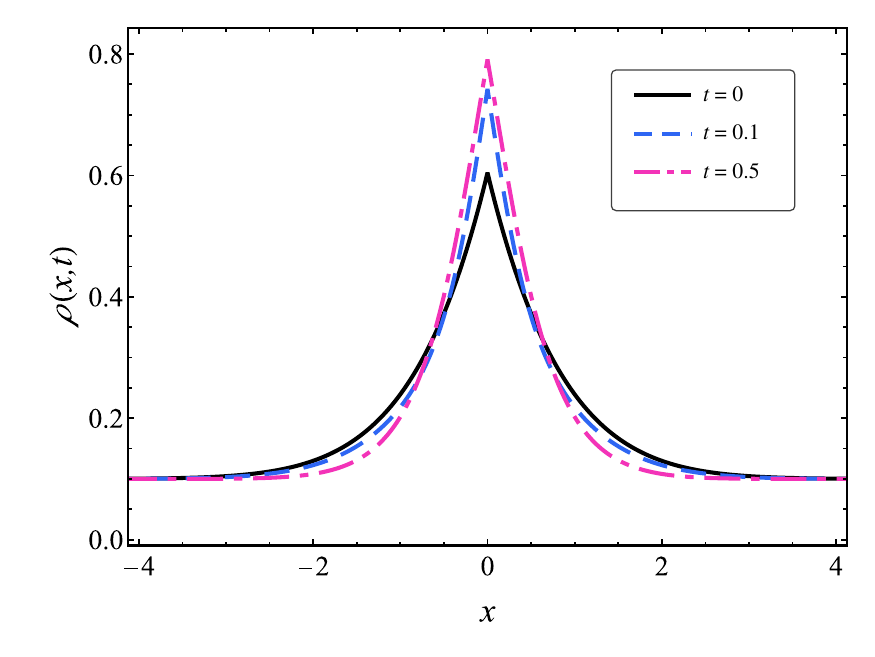}
\caption{Numerical optimal density profiles for $\rho_0=0.1$ and
$\Lambda=5$ at $t=0$, $0.1$, and $0.5$.  Profiles for $1/2<t\leq1$
follow by time reflection.}
\label{sm:fig-profiles}
\end{figure}

The corresponding density at the observation point is shown in
Fig.~\ref{sm:fig-origin} and is symmetric about $t=1/2$ within numerical
accuracy.
\begin{figure}[t]
\centering
\includegraphics[width=0.52\linewidth]
{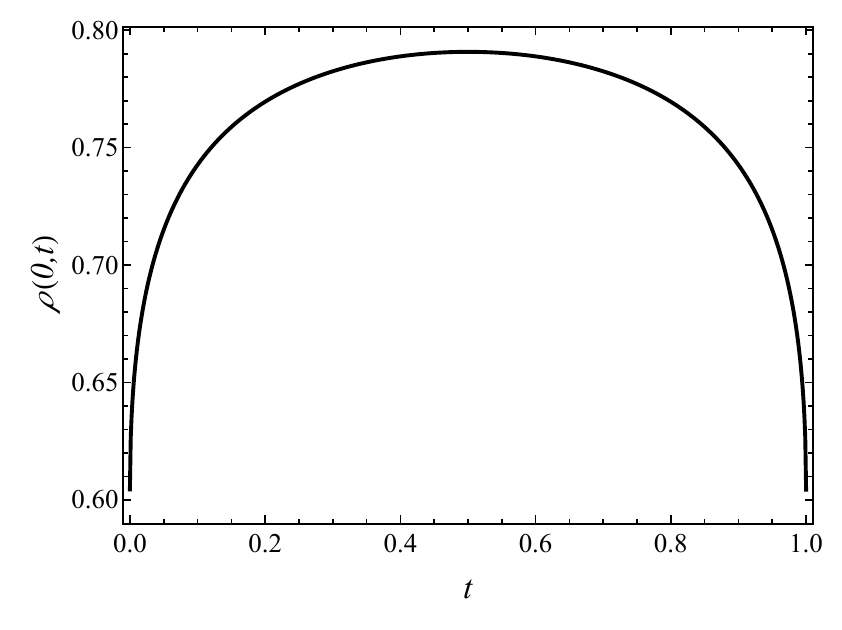}
\caption{Numerical optimal density at the observation point for
$\rho_0=0.1$ and $\Lambda=5$.}
\label{sm:fig-origin}
\end{figure}

\FloatBarrier

\end{widetext}

\end{document}